\documentclass[a4paper,fleqn]{cas-dc}

\usepackage[numbers,sort&compress]{natbib}
\usepackage{mathtools}
\usepackage{tabularx}
\usepackage{xurl}
\usepackage{enumitem}
\usepackage{textcomp}
\usepackage{subcaption}
\newcolumntype{Y}{>{\raggedright\arraybackslash}X}
\def\tsc#1{\csdef{#1}{\textsc{\lowercase{#1}}\xspace}}
\tsc{WGM}
\tsc{QE}

\begin{document}
\let\WriteBookmarks\relax
\def\floatpagepagefraction{1}
\def\textpagefraction{.001}

\shorttitle{DOE-based MV--LV Flexibility Service Provision}
\shortauthors{M. Wang and A. Parisio}

\title[mode=title]{Hierarchical Coordination for Flexibility Services Provision Using Dynamic Operating Envelopes in Integrated MV--LV Distribution Networks}
\tnotemark[1]
\author[1]{Meichen Wang}[orcid=0009-0005-9126-593X]
\ead{meichen.wang@manchester.ac.uk}
\credit{Writing -- original draft, Methodology, Validation, Software, Conceptualization, Data curation, Formal analysis, Visualization, Investigation}

\author[1]{Alessandra Parisio}[orcid=0000-0001-8633-1641]
\cormark[1]
\ead{alessandra.parisio@manchester.ac.uk}
\credit{Supervision, Writing -- review and editing, Project administration, Conceptualization, Methodology}

\affiliation[1]{organization={Department of Electrical and Electronic Engineering},
            addressline={The University of Manchester},
            city={Manchester},
            postcode={M13 9PL},
            state={England},
            country={United Kingdom}}

\cortext[1]{Corresponding author}
\tnotetext[1]{This work was partially supported by Supergen Energy Networks Hub (EP/Y016114/1)}
\begin{abstract}
The increasing penetration of distributed energy resources and flexible residential loads creates opportunities for distribution-level flexibility services, but raises operational risks when aggregators schedule resources without network constraints. This paper proposes a hierarchical coordination framework based on the dynamic operating envelope (DOE) for flexibility service provision in integrated medium-voltage (MV) and low-voltage (LV) distribution networks. The distribution network operator determines customer-level DOEs and a flexibility request at the point of common coupling (PCC), while the LV aggregator schedules residential resources within these envelopes without accessing detailed LV network topology or parameters. DOEs are constructed from Latin hypercube sampling (LHS)-based feasible operating points and represented by convex hulls in the active--reactive power plane. An error analysis framework quantifies outward and inward boundary errors using directional normalised mean absolute error (NMAE) and normalised maximum absolute error (NMaxAE) metrics, thereby distinguishing non-conservative overestimation from conservative underestimation. The framework is validated on an integrated IEEE 33-bus MV network and an 83-customer LV feeder with residential photovoltaic systems, heat pumps, and shiftable loads. Coordinated MV--LV optimisation improves MV operating conditions and generates a feasible flexibility request for the LV aggregator. The final DOE-constrained LV schedule closely tracks the request, reduces post-service rebound, and preserves customer thermal comfort. Although the initial DOE-constrained schedule exhibits residual undervoltage violations, no LV voltage violations are observed after the sensitivity-based refinement step in the studied case. These findings confirm the potential of DOEs as an operational interface for flexibility services provision between DNOs and aggregators.
\end{abstract}


\maketitle

\section{Introduction}
\subsection{Background and motivation}

The transition towards net-zero energy systems is driving a profound transformation in distribution networks, increasing the penetration of distributed energy resources (DERs), such as rooftop photovoltaic (PV) systems, battery energy storage systems and flexible loads \cite{ref1}, and increasing electrical demand. DERs may be connected at either the MV or LV level. Even when DERs are connected to LV feeders, their aggregated operation can affect the upstream MV network. These developments create both opportunities and challenges for integrated MV--LV distribution network operation.

Accommodating increasing demand and DER penetration has typically entailed reinforcing the network infrastructure. However, large-scale grid upgrades are expensive, time-consuming, and difficult to implement quickly enough for the energy transition. As a result, flexibility services provided by distributed resources have attracted growing attention as a cost-effective alternative, allowing network reinforcement to be deferred or reduced \cite{ref2}. In this context, aggregators can coordinate residential DERs and flexible loads to provide flexibility services to distribution network operators (DNOs), thereby supporting network operation. However, unrestricted aggregator control of DERs may itself create new operational risks. If aggregators schedule DERs solely according to economic or service objectives, without considering network constraints, the resulting power injections may violate secure operating limits, for example by causing undervoltage or overvoltage issues. Therefore, how to enable aggregators to utilise distributed flexibility without compromising secure network operation has become an important challenge.

\subsection{Literature review}

Numerous approaches have been considered to address this problem. One possibility is for the DNO to directly manage distributed resources to maintain secure network operation \cite{ref3, ref4}. While this approach is network-aware, it generally requires the DNO to access customer-level resource information and control capabilities. This leads to high communication and computational requirements, weakens the independence of market actors, and may raise end-user privacy concerns. A second possibility is to allow aggregators to directly manage distributed resources. Although this preserves the autonomy of flexibility service providers, it often relies on the assumption that distribution network data are available to aggregators, which is difficult to realise in practice \cite{ref28}. Alternatively, aggregator-based scheduling may be performed without explicitly considering network constraints \cite{ref29}. This avoids the need for detailed network data and helps preserve information separation, but the resulting schedules may violate voltage or thermal limits. A third approach is for the DNO to impose fixed import or export limits at customer connection points and curtail any consumption or generation beyond the predefined limits \cite{ref16}. While fixed limits are simple to implement, they are usually determined under conservative assumptions and may unnecessarily restrict DER utilisation and reduce the amount of flexibility that can be delivered. Overall, the above approaches either require the DNO to directly control customer resources, require aggregators to access detailed network information, or rely on conservative fixed limits. These requirements align poorly with the practical separation of roles among DNOs, aggregators, and end users, as well as with the need to preserve privacy and independent decision making.

To address these challenges, several studies have started to use dynamic operating envelopes (DOEs). DOEs are operating limits that vary over time and across network locations according to available capacity of the local network or the wider power system \cite{ref5}, and can be applied at the DER level or end-user point of connection (POC) to support secure aggregator coordination \cite{ref6,ref7}. An important motivation for using DOEs is their potential to preserve information separation between the DNO and the aggregator, while limiting the need for direct DNO access to customer-level operational details. In principle, the DNO can convert network constraints into operating envelopes, while aggregators or prosumers optimise their own resources within these limits without requiring full access to the network model. However, this feature has not yet been fully developed. Many studies focus mainly on the calculation or allocation of DOEs without further examining how the resulting envelopes would be used for coordination among DNO, aggregator and end user \cite{ref12,ref13,ref14,ref15}. A DOE embedded  peer-to-peer (P2P) trading mechanism has been proposed in \cite{ref21} to preserve distribution network integrity while preventing P2P transactions from being directly monitored by the DNO. In this paper, the DNO retains network parameters, while prosumers negotiate DOEs and P2P trades without disclosing their utility functions or detailed trading information to a central operator. However, the privacy and role separation are defined mainly between the DNO and prosumers in a P2P trading context. Prosumers still exchange trading amounts with their trading partners, and the framework does not consider an aggregator layer or residential flexible resources such as heat pumps and shiftable loads.  The residential demand response scheme in \cite{ref7} demonstrates that privacy between end users and the aggregator can be preserved through distributed control, where household-level sensitive information is retained locally and only limited control variables are exchanged. However, that framework is developed mainly for LV-level demand response, with the DNO primarily responsible for constructing household-level DOEs rather than coordinating with aggregators and end users to determine upstream requirements.

Existing DOE computation methods can be broadly classified into optimal power flow (OPF)-based approaches, sensitivity-based approaches, and sampling and power-flow-based methods. OPF-based approaches formulate DOE calculation or allocation as an explicit optimisation problem with network operating constraints \cite{ref12,ref13}. These approaches provide clear constraint handling and can incorporate allocation objectives such as fairness \cite{ref14, ref13}. Chance-constrained, robust, and stochastic OPF formulations are also developed to account for uncertainties in demand and renewable generation \cite{yi2022fair,ref15,koirala2024dayahead}. However, they typically require accurate network models and may involve high computational or information requirements. Sensitivity-based approaches reduce computational complexity by approximating the relationship between power injections and network states, using voltage sensitivity coefficients, Jacobian-based linearisation, impedance estimates, or data-driven sensitivity functions \cite{ref20,ref_pqoe, lai2022demandresponse}. These methods are computationally attractive, but their accuracy depends on the quality of the linearisation point, measurement data, and sensitivity estimates.  Sampling- and power-flow-based methods generate candidate operating points and retain those satisfying network constraints through power flow simulation. Monte Carlo methods are used to characterise aggregate $P$--$Q$ flexibility at the transmission--distribution interface \cite{heleno2015flexibility,contreras2021computing}. Structured alternatives include progressive sample generation and screening for DER-level polygonal operating envelopes \cite{liu2026samplescreening}, and Latin hypercube sampling with convex-hull construction for household- and feeder-level regions \cite{ref7,ref16}. Related studies investigate the effects of different renewable energy sources \cite{ref17}, load and PV characteristics \cite{ref18}, and the network impact of simultaneous utilisation of allocated operating ranges \cite{ref19}. Compared with OPF or sensitivity-based methods, this class of methods can capture nonlinear and unbalanced network constraints without strong analytical simplifications. However, for sampling-based convex-hull DOEs, finite sampling may omit feasible boundary points, whereas convexification may include infeasible operating points when the underlying region is non-convex. To the best of our knowledge, sampling- and convex-hull-based DOEs have not been explicitly evaluated in terms of separate inward and outward boundary errors, and the effects of sampling density and feasibility thresholds on these two error types remain unclear. 

Beyond envelope computation, DOEs have been increasingly integrated into various applications. In P2P trading, dynamic import and export limits have been used to enable prosumers to trade energy while respecting distribution network constraints \cite{ref21,ref_p2p2g}. Similar ideas have been extended to local energy markets with electric vehicles, where EV charging and discharging decisions are coordinated with market participation under DOE constraints \cite{ref22}. Dynamic export limits have also been combined with shared community energy storage to manage prosumer exports, reduce curtailment, and mitigate voltage or congestion issues \cite{ref23}. In \cite{ref_network_secure_bidding}, DOEs are used to support DER bidding in energy and reserve markets. However, the above studies are designed primarily for specific market mechanisms, and the application of DOEs to flexibility service provision remains limited. Although \cite{ref28} considers DER services as the application background and motivation, it does not develop a specific DER service model. Instead, it focuses on designing DOEs that provide network-secure operating limits for DER service provision. Existing demand response and local flexibility service studies often rely on predefined activation or tracking signals \cite{ref_rigoni,ref7,ref2}. In practical distribution operation, however, flexibility services are typically triggered by the DNO according to forecasted or actual operating requirements such as voltage issues, congestion, or substation capacity constraints. Moreover, these studies usually focus on specific service products or application scenarios, rather than providing a generalised coordination structure. Therefore, it is important to develop a general flexibility service framework in which flexibility requests are derived from network operating requirements.

Despite these advances, three research gaps remain. First, existing DOE studies have made significant progress in computing and allocating operating envelopes. However, the joint use of PCC-level and customer-level DOEs as a common operational interface for hierarchical MV--LV coordination has not been explicitly addressed. In particular, further work is needed to connect upstream DNO operating requirements with downstream aggregator scheduling while preserving information separation between the DNO and the LV aggregator. Second, although convex-hull-based envelopes are widely used, their validation is usually limited to feasibility checks or qualitative comparisons. A systematic framework is needed to quantify whether the generated envelope overestimates infeasible regions or underestimates usable flexibility, and to distinguish errors caused by convexification from those caused by insufficient feasible samples. Third, existing DOE-based flexibility service studies are often tailored to specific service products and rely on predefined activation signals. To the best of our knowledge, a general flexibility service framework is still lacking in which flexibility requests are derived from forecasted or actual DNO operating requirements and translated into actionable scheduling targets for aggregators.

\subsection{Contributions}
To bridge these gaps, this paper proposes a DOE-based hierarchical coordination framework for flexibility service provision in integrated MV--LV distribution networks. The framework is intended for the operational coordination between the DNO and the LV aggregator. The main contributions of this paper are as follows:
\begin{enumerate}
\item A DOE-based hierarchical MV--LV coordination framework is proposed to preserve role separation and limit detailed information exchange among the DNO, the LV aggregator, and end users in integrated MV--LV distribution networks, with DOEs serving as the operational interface between them. The PCC-level DOE constrains the flexibility request issued by the DNO to remain compatible with the aggregate LV feeder capability, while the aggregator schedules heat pumps and shiftable loads without access to detailed LV topology. Because marginal customer-level DOEs do not guarantee joint network feasibility, the framework incorporates ex-post three-phase power-flow verification to identify residual network violations and sensitivity-based corrective constraints for subsequent rescheduling.
\item A directional DOE validation framework is developed to quantify and interpret envelope approximation errors relative to reference feasible regions. Boundary deviations are first classified as outward or inward according to the sign of the boundary error, and directional NMAE and NMaxAE metrics are then calculated separately for the two categories. This distinguishes non-conservative overestimation of the feasible region from conservative underestimation of usable flexibility, and helps identify the effects of convexification, insufficient sampling, and feasibility-threshold tightening. 
\item A general network-need-driven flexibility service formulation is developed to translate MV-level operating requirements into an actionable LV flexibility request for the aggregator. Unlike service models that rely on predefined flexibility activation signals, the proposed formulation derives the request from substation loading and voltage-margin requirements and uses soft service-stress variables to quantify remaining deviations from the desired service target. By separating service-independent constraints from service-specific constraints, the proposed formulation can be adapted to other flexibility products by modifying the PCC request definition, delivery metric, payment rule, ramping requirement, activation window, and performance indicators.

\end{enumerate}

Below, Section 2 presents the overall framework architecture and workflow. Section 3 describes the proposed methodology. Section 4 introduces the case study and presents the results, while Section 5 concludes the paper.

\section{Framework overview}\label{sec:framework}

To enable secure and efficient flexibility service provision in distribution networks, a hierarchical coordination framework is proposed. The framework connects the DNO, aggregators, and distributed energy resources through a flexibility service platform. Within this framework, the DNO determines the operating limits, while aggregators coordinate distributed resources within these limits to deliver flexibility services without requiring knowledge of grid topology or detailed LV network models.

\begin{figure*}[pos=t]
  \centering
  \includegraphics[width=0.8\textwidth]{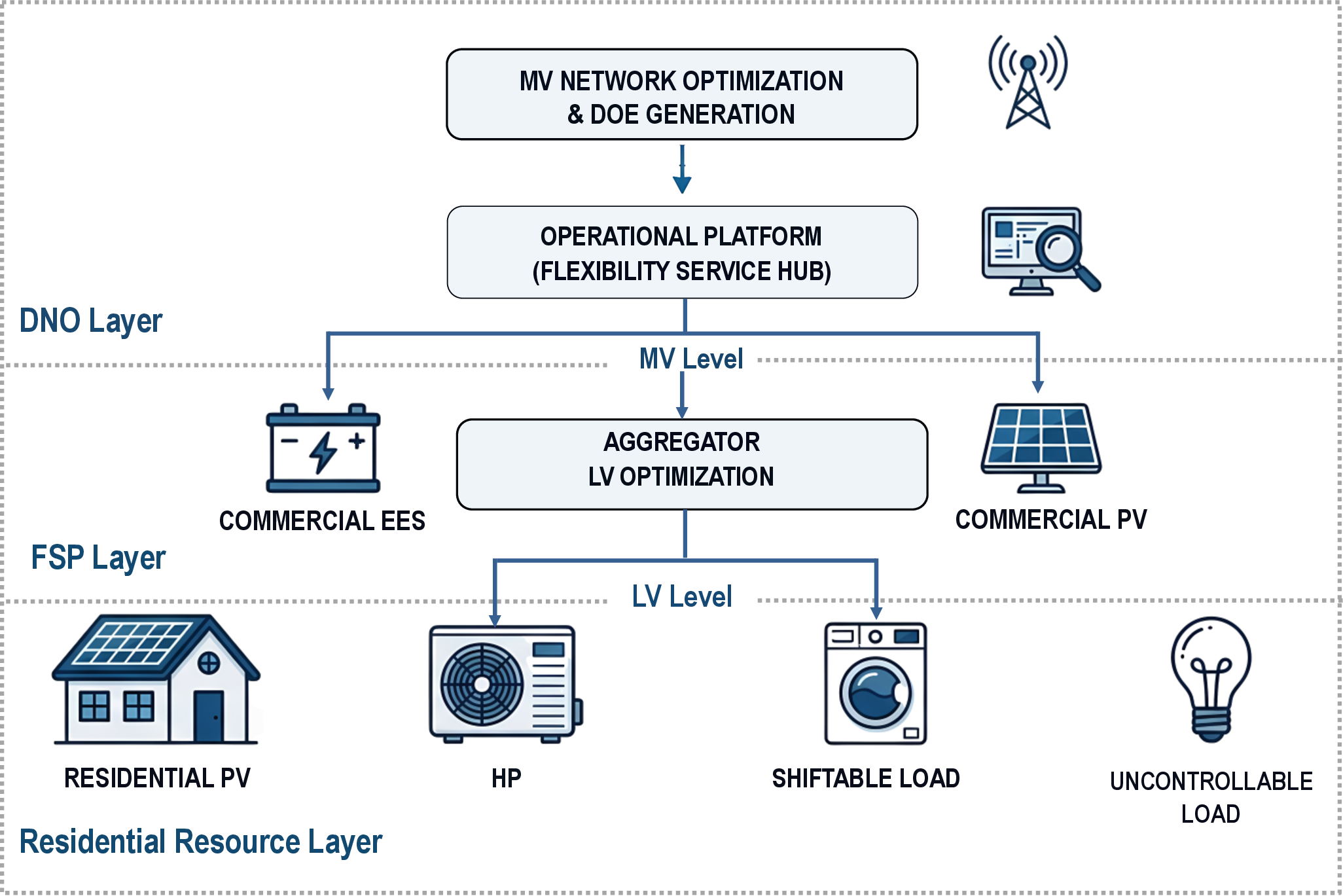}
  \caption{Architecture of flexibility service provision in MV--LV distribution networks.}
  \label{fig:framework}
\end{figure*}

As illustrated in Fig.~\ref{fig:framework}, the proposed framework is organised into three main layers: the DNO layer, the flexibility service provider (FSP) layer, and the residential resource layer. These layers interact through a flexibility service platform that facilitates information exchange and operational coordination between the network operator and distributed resources.

\subsection{Architecture of the proposed flexibility service framework}

Fig.~\ref{fig:framework} illustrates the architecture of the proposed flexibility service framework. At the top level, the DNO determines the dynamic operating envelopes (DOEs) and performs the MV-level optimisation to schedule the resources in the MV network. The optimisation results are translated into request signals for flexibility services.

The calculated operating envelopes and request signals are communicated to the operational platform, referred to as the flexibility service hub. This platform serves as an interface between the DNO and Flexibility Service Providers (FSPs), enabling the exchange of operational constraints and flexibility requests.

At the FSP layer, commercial electrical energy storage (EES) systems and commercial photovoltaic (PV) systems connected to the MV network can participate in flexibility services individually owing to their relatively large capacities. In contrast, small-scale customers such as residential households typically have limited capacity and therefore require aggregation. In this study, an aggregator coordinates residential resources at the LV level and performs LV-level optimisation within the operating envelopes provided by the DNO.

At the residential resource layer, heat pumps (HPs) and shiftable household loads are considered flexible resources, while residential PV systems and uncontrollable loads are treated as inflexible. The aggregator optimises the operation of residential assets to provide flexibility services within the allowable DOEs.
\subsection{Workflow of the proposed methodology}\label{sec:workflow}

The overall workflow of the proposed methodology consists of six main steps.

\textbf{Step 1:} Residential resources provide their operational data, including connection-level injection domains, to the DNO. These domains define the feasible operating ranges of individual customers.

\textbf{Step 2:} Based on these domains, the DNO identifies feasible operating points using Latin hypercube sampling combined with power flow simulations. These feasible operating points are then used to construct individual DOEs for residential customers and an aggregated DOE at the PCC between the MV and LV networks. The individual DOEs are transmitted to the aggregator together with the flexibility service request, while the aggregated DOE is used by the DNO for MV-level optimisation.

\textbf{Step 3:} The DNO performs MV-level optimisation to determine the required flexibility from the LV network while ensuring secure operation of the MV system. The flexibility request, which is based on decision variable $P_{t}^\mathrm{req}$, is then sent to the aggregator.

\textbf{Step 4:} The aggregator performs LV-level optimisation to schedule residential resources according to the received flexibility request and individual DOEs, thereby determining the optimal customer-level operating variables.

\textbf{Step 5:} The DNO incorporates the customer-level active and reactive power trajectories returned by the LV aggregator into the detailed network model and conducts ex-post three-phase power-flow simulations to verify the feasibility of the resulting operating trajectory.

\textbf{Step 6:} If no network violations are detected, the schedule is accepted. If voltage violations are detected, the DNO generates additional constraints for the affected time intervals and sends them back to the LV aggregator for re-dispatch. 

This hierarchical framework reduces the need for the aggregator to have full knowledge of network parameters, while retaining network-security assessment with the DNO through DOE construction and ex-post verification. Since the DNO and aggregators operate as independent entities and interact only through the operational platform, the hierarchical framework also supports independent decision-making between the network operator and flexibility service providers.

\section{Methodology}\label{sec:methodology}

The methodology consists of four main components: dynamic operating envelope construction, error analysis of the generated operating envelopes, hierarchical optimisation for flexibility service provision and ex-post verification and schedule refinement.
\subsection{Dynamic operating envelope construction}

This subsection presents the construction of customer-level DOEs used by the DNO to communicate operating limits to the LV aggregator. The DNO only receives connection-level injection domains for DOE construction. Detailed household load profiles, heat pump parameters, shiftable load preferences, indoor temperatures, and device-level schedules are not required by the DNO. The envelopes approximate the feasible operating regions of individual customer connections based on samples verified through power-flow simulations. The proposed DOE construction procedure follows the sampling-based operating envelope construction method reported in \cite{ref16, ref7}, with adaptations to the LV scheduling problem considered in this study. 

Let $\mathcal{T}$ denote the set of scheduling intervals and let $\mathcal{C}$ denote the set of LV customer connections indexed by $c$. Each connection represents the point at which a residential customer exchanges active and reactive power with the LV feeder. The net injection vector of connection $c$ at time $t$ is defined as
\begin{equation}
\mathbf{z}_{c,t}=\left[p_{c,t}^{\mathrm{inj}},q_{c,t}^{\mathrm{inj}}\right]^{\top}.
\label{eq:doe-z-vector}
\end{equation}
A positive active-power injection indicates export from the customer connection to the LV feeder, whereas a negative active-power injection indicates import from the feeder. 
The construction process comprises the following three steps. 
\subsubsection{Connection-level injection domains}

Before network constraints are considered, the DNO requires a compact description of the active-reactive power range that each LV customer connection can realise at a given time interval. This range is referred to as the local injection domain. 

In this study, residential customers are grouped into flexible and inflexible customers according to the resources available behind their connection points. Flexible customers have controllable resources for flexibility services, whereas inflexible customers contain only uncontrollable demand. Flexible customers are further divided into heat pump customers (HCs) and non-heat pump customers (NCs). HCs may include rooftop photovoltaic (PV) systems, shiftable loads, and heat pumps, while NCs provide flexibility only through shiftable loads. Inflexible customers contain only uncontrollable demand. To provide a unified mathematical representation, heat pumps, shiftable loads, rooftop PV systems, and uncontrollable demand are treated as possible resources behind each customer connection, although not every connection contains all resource types.

For connection $c$ at time $t$, the net active and reactive power injections are expressed as
\begin{align}
p_{c,t}^{\mathrm{inj}} &= \bar{p}_{c,t}^{\mathrm{PV}}-p_{c,t}^{\mathrm{UL}}-p_{c,t}^{\mathrm{SL}}-p_{c,t}^{\mathrm{HP}},
\label{eq:doe-p-inj}\\
q_{c,t}^{\mathrm{inj}} &= \bar{q}_{c,t}^{\mathrm{PV}}-q_{c,t}^{\mathrm{UL}}-q_{c,t}^{\mathrm{SL}}-q_{c,t}^{\mathrm{HP}},
\label{eq:doe-q-inj}
\end{align}
where $\bar{p}_{c,t}^{\mathrm{PV}}$ and $\bar{q}_{c,t}^{\mathrm{PV}}$ are the available active and reactive PV injections, $p_{c,t}^{\mathrm{UL}}$ and $q_{c,t}^{\mathrm{UL}}$ are uncontrollable demand, $p_{c,t}^{\mathrm{SL}}$ and $q_{c,t}^{\mathrm{SL}}$ are signed shiftable-load terms, and $p_{c,t}^{\mathrm{HP}}$ and $q_{c,t}^{\mathrm{HP}}$ are heat-pump demand. Residential rooftop PV systems are typically non-dispatchable due to the limitations imposed by the UK G98/G99 grid connection standards. Therefore, the PV generation is treated as an uncontrollable source and assumed to operate at a fixed power factor.

The controllable demand variables are subject to the following instantaneous operating limits:
\begin{align}
&\underline{p}_{c}^{\mathrm{HP}}\leq p_{c,t}^{\mathrm{HP}} \leq \overline{p}_{c}^{\mathrm{HP}},
\label{eq:doe-hp-limit}\\
&\underline{p}_{c,t}^{\mathrm{SL}} \leq p_{c,t}^{\mathrm{SL}} \leq \overline{p}_{c,t}^{\mathrm{SL}},
\label{eq:doe-sl-limit}
\end{align}
For a connection without a shiftable load or a heat pump, the corresponding power bounds are set to zero, i.e., $\underline{p}_{c,t}^{\mathrm{SL}}=\overline{p}_{c,t}^{\mathrm{SL}}=0$ or $\underline{p}_{c,t}^{\mathrm{HP}}=\overline{p}_{c,t}^{\mathrm{HP}}=0$, respectively. 

For $x\in\{\mathrm{UL},\mathrm{SL},\mathrm{HP}\}$, the bound of reactive power of the loads is given by:
\begin{equation}
\underline{p}_{c,t}^{x}\tan\!\left(\arccos\left(\phi_{c}^{x}\right)\right)\leq q_{c,t}^{x}\leq \overline{p}_{c,t}^{x}\tan\!\left(\arccos\left(\phi_{c}^{x}\right)\right),\\ 
\label{eq:doe-load-q}
\end{equation}
where $\underline{p}_{c,t}^{\mathrm{UL}}=\overline{p}_{c,t}^{\mathrm{UL}}$ and the reactive PV injection is given by
\begin{equation}
\bar{q}_{c,t}^{\mathrm{PV}}=\bar{p}_{c,t}^{\mathrm{PV}}\tan\!\left(\arccos\left(\phi_{c}^{\mathrm{PV}}\right)\right).
\label{eq:doe-pv-q}
\end{equation}
The lower and upper active-reactive injection bounds at the connection-level $c\in\mathcal C$ at time t are calculated by:
\begin{align}
\underline{p}_{c,t}^{\mathrm{inj}} &= \min p_{c,t}^{\mathrm{inj}},
&\overline{p}_{c,t}^{\mathrm{inj}} &= \max p_{c,t}^{\mathrm{inj}},
\label{eq:doe-p-bounds}\\
\underline{q}_{c,t}^{\mathrm{inj}} &= \min q_{c,t}^{\mathrm{inj}},
&\overline{q}_{c,t}^{\mathrm{inj}} &= \max q_{c,t}^{\mathrm{inj}},
\label{eq:doe-q-bounds}
\end{align}
subject to \eqref{eq:doe-p-inj}--\eqref{eq:doe-pv-q}. The resulting local injection domain is then defined as
\begin{equation}
\mathcal{D}_{c,t}=\left\{\mathbf{z}_{c,t}\in\mathbb{R}^{2}:\ \underline{p}_{c,t}^{\mathrm{inj}}\leq p_{c,t}^{\mathrm{inj}}\leq \overline{p}_{c,t}^{\mathrm{inj}},\ \underline{q}_{c,t}^{\mathrm{inj}}\leq q_{c,t}^{\mathrm{inj}}\leq \overline{q}_{c,t}^{\mathrm{inj}}\right\}.
\label{eq:doe-local-domain}
\end{equation}

The domain $\mathcal{D}_{c,t}$ is a connection-level rectangular \(P\)--\(Q\) bounding box used as the sampling search space before network-feasibility screening. In practice, $\mathcal{D}_{c,t}$ would be determined locally by the end user or its energy-management system, and only the resulting injection limits would be communicated to the DNO to protect customer privacy. During the sampling stage, candidate active and reactive injections are sampled within this domain and subsequently screened by three-phase power-flow simulations.

\subsubsection{Feasible operating point identification via LHS}
\label{subsubsec:FOP}
\begin{figure}[pos=t]
  \centering
  \includegraphics[width=0.92\columnwidth]{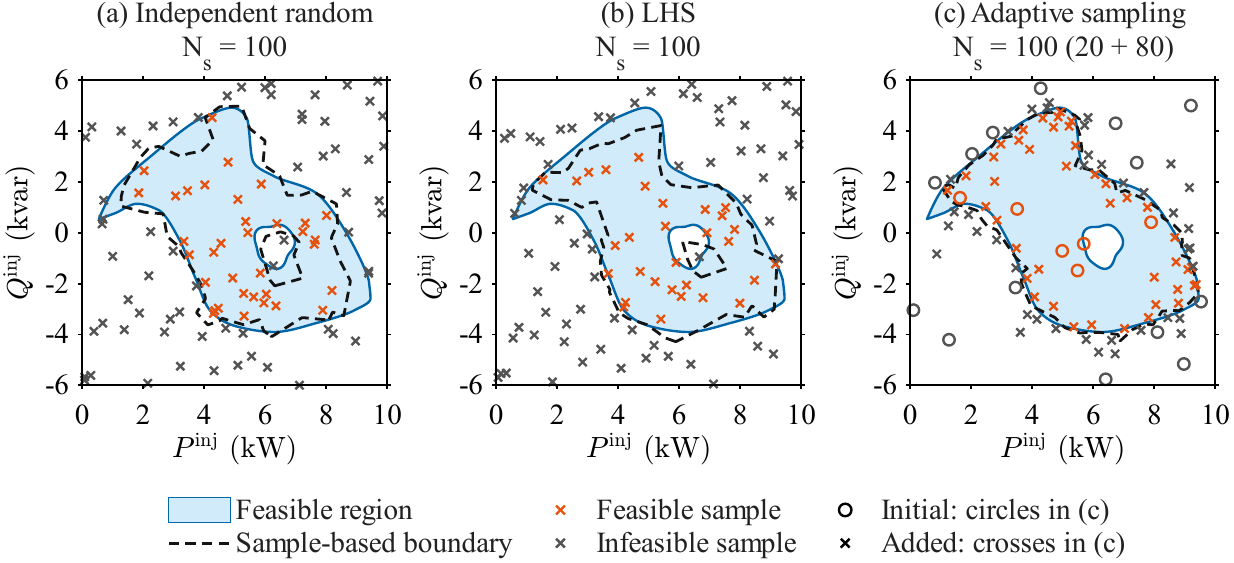}
  \caption{Comparison of sampling strategies.}
  \label{fig:sampling_comparision}
\end{figure}

At each time interval, the DNO evaluates whether simultaneous injections from all customer connections can be accommodated by the LV network. To do this, LHS is used to generate system-level operating scenarios over the set of local injection domains. Let $\Omega_{t}=\{1,\ldots,N_{\mathrm{LHS}}\}$ denote the set of sampled scenarios at time $t$, where $N_{\mathrm{LHS}}$ is the number of Latin hypercube samples. The LHS method is adopted to improve the efficiency of the sampling-based DOE construction. Compared with conventional Monte Carlo sampling, which may require a large number of random samples to obtain sufficient coverage of a high-dimensional operating space, LHS provides stratified marginal coverage over the full candidate domain \cite{ref16}. The number of samples, $N_{\mathrm{LHS}}$, is selected following the coefficient-of-variation-based stopping criterion reported in \cite{ref16,ref18}, where the sampling size is increased until the variation of the output bus-voltage magnitudes becomes sufficiently stable. Boundary-oriented adaptive sampling concentrates additional samples near previously identified feasibility transitions and can therefore improve local boundary refinement. However, if the initial design does not reveal an internal infeasible region, subsequent refinement focused mainly on the detected outer boundary may leave such interior features under-sampled, as shown in Fig.~\ref{fig:sampling_comparision}. 

For scenario $\omega\in\Omega_{t}$, the sampled LV operating state is written as
\begin{equation}
\boldsymbol{\xi}_{t}^{\omega}=\left\{\mathbf{z}_{c,t}^{\omega}\right\}_{c\in\mathcal{C}},
\label{eq:doe-scenario-vector}
\end{equation}
where each $\mathbf{z}_{c,t}^{\omega}=\left[p_{c,t}^{\mathrm{inj},\omega},q_{c,t}^{\mathrm{inj},\omega}\right]^{\top}$ is sampled from $\mathcal{D}_{c,t}$. The marginal active- and reactive-power intervals are stratified by LHS to improve coverage of the multidimensional search space compared with purely random sampling.

For every sampled system state $\boldsymbol{\xi}_{t}^{\omega}$, a three-phase unbalanced power-flow simulation is carried out in OpenDSS. If the sampled operating point violates network constraints such as voltage limits, it is discarded. The feasible operating point set for customer connection $c$ is then given by
\begin{equation}
\mathcal{F}_{c,t}=\left\{\mathbf{z}_{c,t}^{\omega}:\omega\in\Omega_{t}^{\mathrm{feas}}\right\},
\label{eq:doe-feasible-samples}
\end{equation}
where $\Omega_{t}^{\mathrm{feas}}$ denotes the set of feasible scenario indices retained after power-flow-based feasibility checking at time $t$.

\subsubsection{Polytopic DOE construction and information exchange}
\label{subsec:polytopic-doe}

The feasible sample set $\mathcal{F}_{c,t}$ is converted into a DOE by constructing its convex hull in the active--reactive power plane. The DOE of connection $c$ at time $t$ is defined as
\begin{equation}
\mathcal{E}_{c,t}=\operatorname{conv}\left(\mathcal{F}_{c,t}\right).
\label{eq:doe-envelope-convex-hull}
\end{equation}
To make the envelope amenable to optimisation, the convex polygon is represented in half-space form:
\begin{equation}
\mathcal{E}_{c,t}=\left\{\mathbf{z}_{c,t}\in\mathbb{R}^{2}:\mathbf{A}_{c,t}\mathbf{z}_{c,t}\leq\mathbf{b}_{c,t}\right\},
\label{eq:doe-envelope-halfspace}
\end{equation}
where $\mathbf{A}_{c,t}$ and $\mathbf{b}_{c,t}$ define the linear inequalities of the DOE. The convex hull and half-space transformation are implemented using the MPT3 toolbox \cite{ref40}.

Since customer-level DOEs are constructed by projecting feasible system-level samples onto each customer and then taking the convex hull of each projected set, this gives an individual feasible-looking region, but it does not guarantee that arbitrary combinations of customer points inside those individual DOEs are jointly feasible for the LV network.

In addition to individual customer-level DOEs, an aggregate envelope at the MV--LV PCC is constructed for the MV-level optimisation. For each feasible system-level scenario, the corresponding active- and reactive-power exchanges at the feeder head are obtained directly from the OpenDSS power-flow solution. The PCC operating point is therefore defined as
\begin{equation}
\mathbf z_t^{\mathrm{PCC},\omega}
=
\begin{bmatrix}
p_t^{\mathrm{PCC},\omega}\\
q_t^{\mathrm{PCC},\omega}
\end{bmatrix},
\qquad
\omega\in\Omega_t^{\mathrm{feas}},
\end{equation}
where $p_t^{\mathrm{PCC},\omega}$ and $q_t^{\mathrm{PCC},\omega}$ denote the feeder-head active- and reactive-power exchanges.

The PCC-level DOE is then constructed as the convex hull of these aggregate feasible samples:
\begin{equation}
\mathcal E_t^{\mathrm{PCC}}
=
\operatorname{conv}
\left(
\left\{
\mathbf z_t^{\mathrm{PCC},\omega}
:
\omega\in\Omega_t^{\mathrm{feas}}
\right\}
\right) .
\end{equation}
Its half-space representation is given by
\begin{equation}
\mathcal E_t^{\mathrm{PCC}}
=
\left\{
\mathbf z_t^{\mathrm{PCC}}\in\mathbb R^2:
\mathbf A_t^{\mathrm{PCC}}
\mathbf z_t^{\mathrm{PCC}}
\le
\mathbf b_t^{\mathrm{PCC}}
\right\}.
\end{equation}
The matrices $\mathbf{A}_{c,t}$ and $\mathbf{b}_{c,t}$ are passed to the LV aggregator and are used as customer-level operating constraints in the LV scheduling problem. The PCC-level envelope is retained by the DNO and used in the MV-level optimisation to constrain the requested LV flexibility within the estimated aggregate LV operating region. Using this DOE-based operational interface, the aggregator can schedule heat pumps and shiftable loads subject to customer-level DOE constraints, while the DNO does not need to reveal detailed LV network topology or parameters.

\subsection{Error analysis of the generated operating envelopes}

To evaluate the accuracy of the generated operating envelopes, an error analysis is conducted by comparing the envelope obtained from the convex hull of sampled feasible points with a reference feasible region. The reference feasible region is constructed using a high-resolution point-wise simulation method \cite{ref9,ref30}, which evaluates network feasibility over a dense grid of operating points. This provides a close numerical approximation of the underlying feasible region and serves as a benchmark for quantifying boundary deviations. Since the generated envelope is constructed from finite feasible samples and then convexified, its mismatch with the reference feasible region can be characterised by two directional boundary deviations: outward and inward deviations. Outward deviations occur when the generated envelope extends beyond the reference feasible boundary, leading to overestimation. Inward deviations occur when the generated envelope remains inside the reference feasible boundary, leading to underestimation and loss of usable flexibility.
Outward deviations are typically associated with convexification over non-convex feasible regions, whereas inward deviations may be caused by insufficient boundary sampling  or stricter feasibility thresholds.

Boundary-based metrics are used to quantify the difference between the generated envelope boundary and the reference feasible boundary. To distinguish the two error sources, the boundary points are classified according to the sign of $e_k$, and the corresponding directional NMAE and NMaxAE are defined as follows \cite{ref9}:
\begin{align}
\mathrm{NMAE}_{out} &= \frac{1}{m_{+}}\sum_{e_k>0}\frac{|e_k|}{S_{ref}}\times 100\%, \label{26}\\
\mathrm{NMAE}_{in} &= \frac{1}{m_{-}}\sum_{e_k<0}\frac{|e_k|}{S_{ref}}\times 100\%. \label{27}
\end{align}
\begin{align}
\mathrm{NMaxAE}_{out} &= \max_{e_k>0}\left(\frac{|e_k|}{S_{ref}}\right)\times 100\%, \label{28}\\
\mathrm{NMaxAE}_{in} &= \max_{e_k<0}\left(\frac{|e_k|}{S_{ref}}\right)\times 100\%. \label{29}
\end{align}
where $m_{+}$ and $m_{-}$ denote the numbers of outward and inward boundary deviations, respectively. When no outward deviations occur (\(m_+=0\)), both NMAEout and NMaxAEout are defined as zero. Similarly, when no inward deviations occur (\(m_-=0\)), both NMAEin and NMaxAEin are defined as zero. $e_k$ is the error between the $k$ th boundary point on the reference feasible boundary and the corresponding point on the generated envelope boundary. 

The errors are evaluated separately in the horizontal and vertical directions. The horizontal error is defined as the difference between two points with the same ordinate, while the vertical error is defined as the difference between two points with the same abscissa. For horizontal comparisons, the leftmost and rightmost intersections of each boundary with a line of constant reactive power are identified and matched separately. Similarly, for vertical comparisons, the lowest and highest intersections are matched at a constant active-power level. When multiple intersections occur, only the outermost intersections are considered. Scan lines with fewer than two intersections on either boundary are excluded from the error calculation.

A positive value of $e_k$ indicates that the generated envelope extends beyond the reference feasible boundary in that direction, which is mainly associated with convexification error. A negative value is associated with sampling insufficiency error, since the envelope fails to reach the reference boundary due to missing or sparse samples.

The errors are normalised by the characteristic ranges of the reference feasible region:
\begin{align}
S_{\mathrm{ref},P} &= P_{\max} - P_{\min}, \label{30}\\
S_{\mathrm{ref},Q} &= Q_{\max} - Q_{\min}. \label{31}
\end{align}
Accordingly, the horizontal and vertical errors are normalised by the characteristic ranges of the reference feasible region in the active- and reactive-power directions, respectively. In other words, $S_\mathrm{ref}=S_{\mathrm{ref},P}$ is used for horizontal errors, while $S_\mathrm{ref}=S_{\mathrm{ref},Q}$ is used for vertical errors.

\subsection{Hierarchical optimisation framework for flexibility service provision}

During periods of high network loading, the DNO procures flexibility services from FSPs to avoid violations of substation capacity limits and mitigate voltage-security issues in distribution networks.

In this study, a hierarchical optimisation framework is adopted to coordinate flexibility provision between the DNO and aggregators. At the MV level, the DNO performs a network optimisation to determine the flexibility request at the MV--LV interface. This optimisation coordinates MV-side PV generation, EES charging and discharging, and the active and reactive power exchange at the PCC. The resulting flexibility requirement is sent to FSPs as a request signal.

Aggregators act as FSPs and, upon receiving the request signal, perform LV-level optimisation. In this stage, the aggregator schedules residential resources connected to the LV network to provide the required flexibility while respecting the operating envelopes of individual customers. The overall hierarchical optimisation process is described in Section \ref{sec:workflow}.

\begin{figure}[pos=t]
  \centering
  \includegraphics[width=0.95\columnwidth]{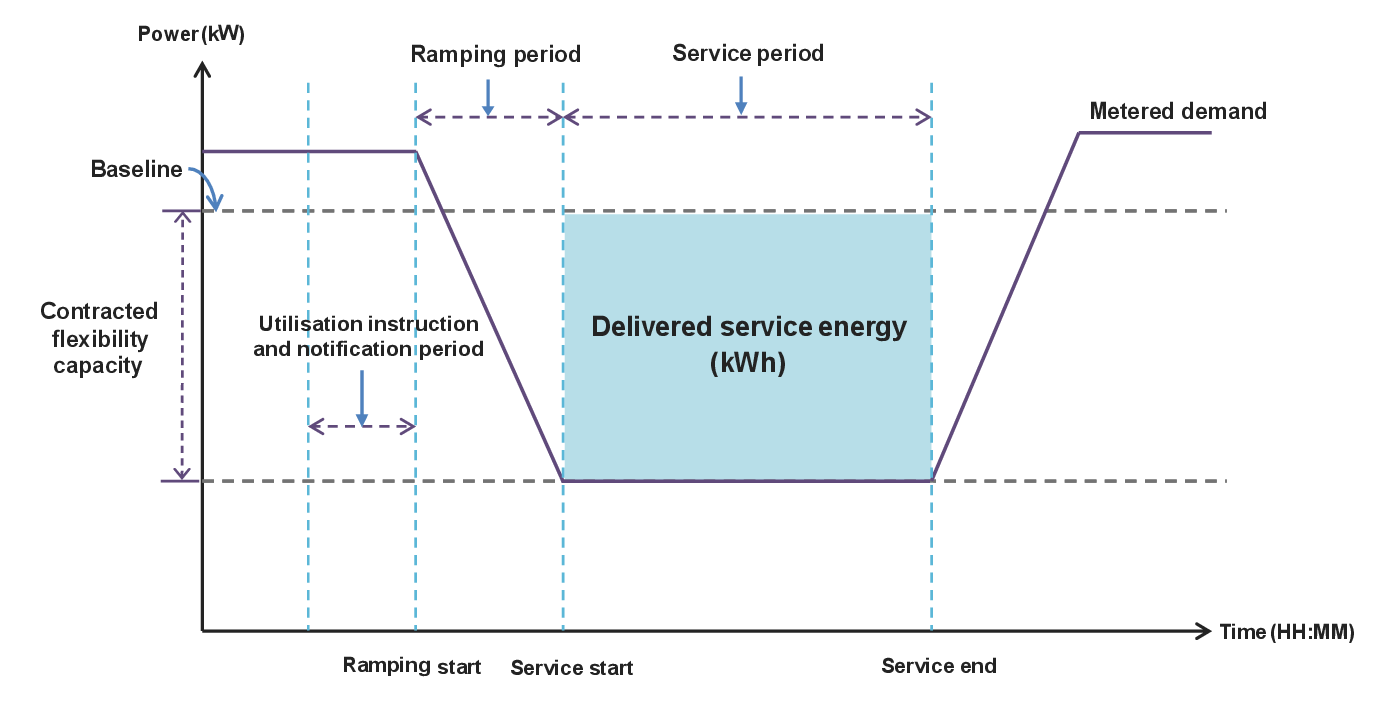}
  \caption{Schematic representation of the flexibility service delivery. Adapted from the authors' previous conference work \cite{ref2}.}
  \label{fig:flex-service}
\end{figure}

Fig.~\ref{fig:flex-service} presents a schematic illustration of the flexibility service considered in this study. When flexibility is activated, the FSP adjusts its power consumption relative to the baseline within the instructed time window.

The framework is developed under several assumptions. First, the framework is formulated in a deterministic setting. In the case study, residential demand and PV generation profiles are sampled from profile pools to represent household diversity and scenario-level variability; once selected, these profiles and the ambient-temperature trajectory are treated as known inputs over the scheduling horizon. Forecast errors and recourse decisions under uncertainty are not explicitly modelled. Second, communication delays and uncertainties in data exchange between the DNO and the LV aggregator are not explicitly considered. Third, the MV network is represented using a linearised DistFlow formulation, which provides an adequate approximation for radial distribution networks with moderate voltage deviations. At the LV level, detailed three-phase power-flow simulations are retained for DOE construction and ex-post verification.

\subsubsection{MV-level formulations}

At the MV level, the DNO performs an optimisation to determine the flexibility request to be sent to the LV aggregator while maintaining secure MV network operation. The optimisation schedules MV-side PV generation, EES charging/discharging, and the active and reactive power exchange at the MV--LV interface.

Let $\mathcal{T}$ denote the set of time periods, with $T=96$ and $\Delta t = 0.25\,\mathrm{h}$. Let $\mathcal{N}$ denote the set of MV buses, $\mathcal{N}^{+}$ the set of non-slack buses, $\mathcal{G}$ the set of MV-connected PV units, and $\mathcal{S}$ the set of EES units. The PCC bus connected to the LV network is denoted by $b_\mathrm{PCC}$. The flexibility service window is denoted by $\mathcal{T}^\mathrm{ser}$, and the remaining periods are denoted by $\mathcal{T}^\mathrm{non}$.

The MV-level objective is formulated to prioritise the reduction of network-service stress during the service window, while also penalising PV curtailment, reactive support, EES cycling, and unnecessary LV flexibility request. The objective is
\begin{equation}
\begin{aligned}
\min\ J_{\mathrm{MV}} ={}& W_\mathrm{sub}\sum_{t\in\mathcal{T}^\mathrm{ser}}s_t^{\mathrm{P}}\Delta t
+ W_{\mathrm{V}}\sum_{t\in\mathcal{T}^\mathrm{ser}}\sum_{j\in\mathcal{N}^{+}}s_{j,t}^{\mathrm{V}}\Delta t \\
&+ W_\mathrm{PV}\sum_{t\in\mathcal{T}}\sum_{g\in\mathcal{G}}\left(\overline{P}_{g,t}^\mathrm{PV}-P_{g,t}^\mathrm{PV}\right)\Delta t \\
&+ W_{\mathrm{Q}}\sum_{t\in\mathcal{T}}\sum_{g\in\mathcal{G}}Q_{g,t}^\mathrm{PV}\Delta t \\
&+W_\mathrm{EES}\sum_{t\in\mathcal{T}}\sum_{s\in\mathcal{S}}\left(P_{s,t}^\mathrm{ch}+P_{s,t}^\mathrm{dch}\right)\Delta t \\
&+ W_\mathrm{LV}\sum_{t\in\mathcal{T}^\mathrm{ser}}P^\mathrm{req}_{t}\Delta t.
\end{aligned}
\label{32}
\end{equation}
Here, $s_t^{\mathrm{P}}$ is the residual substation service-stress variable, and $s_{j,t}^{\mathrm{V}}$ is the voltage-margin shortfall variable. $P^\mathrm{req}_{t}$ is the requested LV flexibility at the PCC. $\overline{P}_{g,t}^{\mathrm{PV}}$ denotes the available active power output of PV unit $g$ at time $t$, while $P_{g,t}^{\mathrm{PV}}$ denotes the scheduled active power output of PV unit $g$ after curtailment. Therefore, $\overline{P}_{g,t}^{\mathrm{PV}}-P_{g,t}^{\mathrm{PV}}$ represents the curtailed PV active power. $Q_{g,t}^{\mathrm{PV}}$ represents the reactive power output of PV unit $g$ at time $t$. $P_{s,t}^{\mathrm{ch}}$ and $P_{s,t}^{\mathrm{dch}}$ denote the charging and discharging power of EES unit $s$ at time $t$, respectively. $W_{\mathrm{sub}}$, $W_{\mathrm{V}}$, $W_{\mathrm{PV}}$, $W_{\mathrm{Q}}$, $W_{\mathrm{EES}}$, and $W_{\mathrm{LV}}$ are weighting coefficients. In the implementation, the substation service-stress and voltage-margin terms are assigned higher weights so that network-service requirements are prioritised.

\textbf{Network power flow constraints}

The MV network power flow is modelled using the linearised DistFlow formulation \cite{ref41}. For compactness, the branch power balance equations and voltage-drop equation are provided in Appendix~\ref{app:distflow_ees}. Let $\mathcal{G}_j$ and $\mathcal{S}_j$ denote the sets of MV-connected PV units and EES units located at bus $j$, respectively. If no unit of a given type is connected to bus $j$, the corresponding set is empty and the associated summation is equal to zero. The nodal power injections at MV bus $j$ are defined as

\begin{align}
p_{j,t}
&=
\sum_{g\in\mathcal{G}_j} P^{\mathrm{PV}}_{g,t}
-
\sum_{s\in\mathcal{S}_j}
\left(
P^{\mathrm{ch}}_{s,t}
-
P^{\mathrm{dch}}_{s,t}
\right)
-
P^{L}_{j,t}
+
\chi_j p^{\mathrm{PCC}}_{t},
\label{eq:mv_nodal_active}
\\
q_{j,t}
&=
\sum_{g\in\mathcal{G}_j} Q^{\mathrm{PV}}_{g,t}
-
Q^{L}_{j,t}
+
\chi_j q^{\mathrm{PCC}}_{t},
\label{eq:mv_nodal_reactive}
\end{align}
where $P^{L}_{j,t}$ and $Q^{L}_{j,t}$ are fixed MV-level loads excluding the controllable LV feeder at the PCC. The binary parameter \(\chi_j\) is equal to one when \(j = b_{\mathrm{PCC}}\) and zero otherwise. The variables $p^\mathrm{PCC}_{t}$ and $q^\mathrm{PCC}_\mathrm{t}$ denote the net active and reactive injections from the LV feeder into the MV network. Positive values indicate injection from the LV feeder to the MV network.

\textbf{PCC flexibility request and DOE constraint}

Let $P^{\mathrm{base,LV}}_{t}$ denote the baseline net active-power demand at the PCC under no-service conditions, calculated as the aggregate baseline household demand minus residential PV generation, with LV feeder losses neglected. The active PCC injection is linked to the requested LV flexibility by
\begin{equation}
p_t^{\mathrm{PCC}} = P_{t}^{\mathrm{req}} - P_{t}^{\mathrm{base,LV}},\qquad
t\in\mathcal T . \label{40}
\end{equation}
Thus, a positive request $P^\mathrm{req}_{t}$ corresponds to a reduction in LV demand relative to the baseline.

The LV flexibility request is only activated during the service window:
\begin{align}
& P_{t}^\mathrm{req} = 0, \quad &&\forall t\in\mathcal{T}^{\mathrm{non}}, \label{41}\\
& 0 \leq P_{t}^\mathrm{req} \leq\overline P^\mathrm{req}, \quad&& \forall t\in\mathcal{T}^\mathrm{ser}. \label{42}
\end{align}
The PCC operating point is constrained by the aggregate PCC-level DOE constructed in Section \ref{subsec:polytopic-doe}:
\begin{equation}
\mathbf A^\mathrm{PCC}_{t}
\begin{bmatrix}
p^\mathrm{PCC}_{t}\\
q^\mathrm{PCC}_{t}
\end{bmatrix}
\le
\mathbf b^\mathrm{PCC}_{t},
\qquad
\forall t\in\mathcal T .
\label{43}
\end{equation}
The variable $q^\mathrm{PCC}_{t}$ is used to ensure that the active flexibility request is compatible with the feasible active-reactive exchange region of the LV feeder. If only active-power flexibility is procured, the DNO sends $P^\mathrm{req}_{t}$ to the aggregator, while $q^\mathrm{PCC}_{t}$ remains an auxiliary MV-level variable.

\textbf{Voltage and substation capacity constraints}

Voltage limits are enforced as
\begin{equation}
V_{\min}^{2}\leq U_{j,t}\leq V_{\max}^{2}, \qquad
\forall j\in\mathcal N,\; t\in\mathcal T .\label{44}
\end{equation}

The substation active power is represented by the first branch active power flow:
\begin{equation}
P_t^\mathrm{sub}=P_{0j_0,t},
\qquad
\forall t\in\mathcal T, \label{45}
\end{equation}
where $j_0$ is the first downstream bus connected to the slack bus. The hard import and export limits are
\begin{equation}
B^\mathrm{export}\leq P_t^\mathrm{sub}\leq B^\mathrm{import},\quad \forall t\in\mathcal{T}, \label{46}
\end{equation}
where $B^{\mathrm{export}}<0$ and $B^{\mathrm{import}}>0$. To guide flexibility procurement during the service window, a soft service target is introduced. The residual substation stress $s_t^\mathrm{P}$ satisfies
\begin{equation}
s_t^\mathrm{P}\geq P_t^\mathrm{sub}-B^\mathrm{service},\quad \forall t\in\mathcal{T}^\mathrm{ser}. \label{47}
\end{equation}
with
\begin{equation}
0\leq s_t^\mathrm{P}\leq \overline{s}^\mathrm{P},\quad \forall t\in\mathcal{T}. \label{48}
\end{equation}
Outside the service period,
\begin{equation}
s_t^\mathrm{P}=0,\quad \forall t\in\mathcal{T}^\mathrm{non}. \label{49}
\end{equation}
Here, $B^\mathrm{service}$ is the desired maximum substation import during the service window. The variable $s^\mathrm{P}_{t}$ does not relax the hard substation limit in \eqref{46}; it only measures the remaining deviation from the service target. Similarly, the voltage-margin shortfall variable $s_{j,t}^\mathrm{V}$ is defined as
\begin{equation}
s_{j,t}^\mathrm{V}\geq \left(V^\mathrm{service}\right)^2-U_{j,t},\quad \forall j\in\mathcal{N}^{+},\ t\in\mathcal{T}^\mathrm{ser}. \label{50}
\end{equation}
It is bounded by
\begin{equation}
0\leq s_{j,t}^\mathrm{V}\leq \overline{s}^\mathrm{V},\quad \forall j\in\mathcal{N}^{+},\ t\in\mathcal{T}, \label{51}
\end{equation}
and set to zero outside the service period:
\begin{equation}
s_{j,t}^{V}=0,\quad \forall j\in\mathcal{N}^{+},\ t\in\mathcal{T}^{non}. \label{52}
\end{equation}
The voltage-margin shortfall is used to encourage a sufficient voltage margin during the service window and does not relax the hard voltage limits in \eqref{44}.

\textbf{PV operation constraints}

For each MV-connected PV unit, the dispatched active power is
\begin{equation}
P_{g,t}^\mathrm{PV}=\overline{P}_{g,t}^\mathrm{PV}\alpha^{\mathrm{PV}}_{g,t}, \qquad
\forall g\in\mathcal G,\; t\in\mathcal T , \label{53}
\end{equation}
where $\overline P^\mathrm{PV}_{g,t}$ is the available PV active power and $\alpha^{\mathrm{PV}}_{g,t}$ is the PV active power control variable that is bounded by
\begin{equation}
0\leq \alpha^{\mathrm{PV}}_{g,t}\leq 1. \label{54}
\end{equation}
The PV reactive power capability is constrained by
\begin{align}
& 0\leq Q_{g,t}^\mathrm{PV} \leq P_{g,t}^\mathrm{PV}\tan\!\left(\arccos(\varphi_{\min})\right), 
\forall g\in\mathcal G,\; t\in\mathcal T\label{55}\\
& \sqrt{\left(P_{g,t}^\mathrm{PV}\right)^2+\left(Q_{g,t}^\mathrm{PV}\right)^2} \leq  S_{g}^\mathrm{PV}, \forall g\in\mathcal G,\; t\in\mathcal T\label{56}
\end{align}
where $\varphi_{\min}$ is the minimum power factor and $S^\mathrm{PV}_{g}$ is the inverter apparent-power rating.

\textbf{EES operation constraints}

The EES charging/discharging power limits, binary operating logic, stored-energy dynamics, energy bounds, and initial condition are reported
in Appendix~\ref{app:distflow_ees}.
\subsubsection{LV level formulations}

At the LV level, the aggregator performs optimisation to schedule residential flexible resources in response to the flexibility request issued by the DNO. The DNO provides the baseline demand profile, the requested flexibility capacity, and the individual customer-level DOEs. The aggregator then coordinates heat pumps and shiftable loads within customer comfort and operating constraints. Residential PV generation and inflexible demand are treated as non-dispatchable. This formulation enables the aggregator to deliver flexibility services without requiring access to detailed network topology or parameters.

Let $\mathcal{C}$ denote the set of customer connections indexed by $c$, and $\mathcal{T}$ denote the set of 15-min time intervals indexed by $t$, with $T=96$ and $\Delta t=0.25$~h. The set of heat-pump households is denoted by $\mathcal{C}^\mathrm{HP}$, and households without heat pumps are denoted by $\mathcal{C}^\mathrm{noHP}$. The service window is denoted by $\mathcal{T}^\mathrm{ser}$, the ramping period by $\mathcal{T}^\mathrm{ramp}$, and the post-service period by $\mathcal{T}^\mathrm{post}$.

\textbf{Objective function and utilisation payment}

The LV-level objective is to maximise the utilisation payment obtained from delivering the requested flexibility service. The optimisation problem is formulated as
\begin{equation}
\max\ \mu\sum_{t\in\mathcal{T}^\mathrm{ser}}P_{t}^\mathrm{req}P_{p,t}\,\Delta t. \label{57}
\end{equation}
where $\mu$ represents the utilisation payment rate, $P_{t}^\mathrm{req}$ is the active flexibility request determined by the MV-level optimisation.

The payment proportion $P_{p,t}$ is calculated using a piecewise model adapted from \cite{ref2}. The service  constraints used below are also adapted from the same source. For $t\in\mathcal T^\mathrm{ser}$, the payment proportion is defined as
\begin{equation}
P_{p,t}=\begin{cases}
1, & D_{p,t}\geq 1-G_f,\\
0, & D_{p,t}\leq L_d,\\
\dfrac{D_{p,t}-L_d}{1-G_f-L_d}, & L_d < D_{p,t} < 1-G_f,
\end{cases}
\label{58}
\end{equation}
where $D_{p,t}$ is the delivery ratio, $G_f$ is the grace factor, and $L_d$ is the minimum delivery threshold. The grace factor represents the tolerated shortfall from full delivery. Therefore, full payment is awarded when $D_{p,t}\geq 1-G_f$. As the delivery ratio decreases from $1-G_f$ to $L_d$, the payment proportion decreases linearly from 1 to 0. If $D_{p,t}\leq L_d$, no utilisation payment is awarded. In practical implementations using modelling interfaces and commercial solvers such as YALMIP and Gurobi, these piecewise-linear terms can be automatically reformulated using auxiliary variables and additional constraints, potentially resulting in a mixed-integer linear programming (MILP) representation during the solution process \cite{ref_gurobi_constraints, ref_yalmip_nonlinearoperators}. 

The delivery ratio $D_p$ is defined as 
\begin{equation}
D_{p,t} = \frac{A_{d,t}}{P_{t}^\mathrm{req}}, 
\label{eq:delivery-ratio}
\end{equation}
where $P_{t}^\mathrm{req}$ is the requested flexibility capacity and $A_{d,t}$ is the actual delivered power at time $t$. For intervals with ${P_{t}^\mathrm{req}}=0$, $D_p$ is defined as zero. The actual delivered power is calculated as:
\begin{equation}
A_{d,t}
=
P_{D,t}^\mathrm{base,LV}
-
P_{D,t}^\mathrm{LV} .
\label{eq:actual-delivery}
\end{equation}
where $P_{D,t}^\mathrm{LV}$ denotes the total active-power demand of the LV network, and $P_{D,t}^\mathrm{base,LV}$ denotes the corresponding baseline demand under no-service conditions. Unlike the PCC net demand defined in \eqref{40}, these quantities exclude residential PV generation. Since residential PV generation remains unchanged between the baseline and optimised schedules, its contribution cancels when calculating demand reduction. Therefore, neglecting changes in LV feeder losses, the aggregate household demand reduction ($A_{d,t}$) is used to approximate the flexibility delivered at the PCC.

\textbf{Customer-level DOE constraints}

The power injections of each household must remain within the customer-level DOE determined by the DNO:
\begin{equation}
\mathbf A_{c,t}
\begin{bmatrix}
p^\mathrm{inj}_{c,t}\\
q^\mathrm{inj}_{c,t}
\end{bmatrix}
\le
\mathbf b_{c,t},
\qquad
\forall c\in\mathcal C,\; t\in\mathcal T .
\label{61}
\end{equation}
The active and reactive power injections are given by
\begin{align}
p_{c,t}^\mathrm{inj} &= \overline{p}_{c,t}^\mathrm{PV}-p_{D,c,t},\quad \forall c\in\mathcal{C},\ t\in\mathcal{T}, \label{62}\\
q_{c,t}^\mathrm{inj} &= \overline{q}_{c,t}^\mathrm{PV}-q_{D,c,t},\quad \forall c\in\mathcal{C},\ t\in\mathcal{T}. \label{63}
\end{align}
Here, $\overline p^\mathrm{PV}_{c,t}$ and $\overline q^\mathrm{PV}_{c,t}$ are non-dispatchable PV injections. The active and reactive demand terms are
\begin{align}
p_{D,c,t}
&=
p^\mathrm{UL}_{c,t}
+
p^\mathrm{HP}_{c,t}
+
p^\mathrm{SL}_{c,t},
\label{eq:lv-active-demand}\\
q_{D,c,t}
&=
q^\mathrm{UL}_{c,t}
+
q^\mathrm{HP}_{c,t}
+
q^\mathrm{SL}_{c,t},
\label{eq:lv-reactive-demand}
\end{align}
where $p^\mathrm{UL}_{c,t}$ and $q^\mathrm{UL}_{c,t}$ are uncontrollable demand, $p^\mathrm{HP}_{c,t}$ and $q^\mathrm{HP}_{c,t}$ are heat-pump demand, and $p^\mathrm{SL}_{c,t}$ and $ q^\mathrm{SL}_{c,t}$ are the signed active- and reactive-power shifting terms.

\textbf{Shiftable-load constraints}

The shiftable-load model follows the signed time-shiftable load representation \cite{ref_idr_cies}. The variable \(p^{\mathrm{SL}}_{c,t}\) is a signed time-shiftable load term. A positive \(p^{\mathrm{SL}}_{c,t}\) indicates an increase in demand due to load shifted into time interval \(t\), whereas a negative value indicates a reduction in demand due to load shifted away from that interval. The signed shiftable load is bounded by
\begin{equation}
\underline{p}^\mathrm{SL}_{c,t}\leq  p^\mathrm{SL}_{c,t}\leq \overline{p}^\mathrm{SL}_{c,t}, \qquad\forall c\in\mathcal C,\; t\in\mathcal T. \label{66}
\end{equation}
where $\underline{p}^\mathrm{SL}_{c,t}\leq0\leq \overline{p}^\mathrm{SL}_{c,t}$. For customers without shiftable loads, both bounds are set to zero.

To ensure the total amount of load shifted into some intervals is equal to the amount shifted away from other intervals, shiftable loads satisfy the energy neutrality constraint
\begin{equation}
\sum_{t\in\mathcal T}p^\mathrm{SL}_{c,t}=0, \qquad
\forall c\in\mathcal C . \label{65}
\end{equation}

The reactive-power term associated with the shiftable load is determined by the load power factor
\begin{equation}
q^\mathrm{SL}_{c,t}=p^\mathrm{SL}_{c,t}\tan\!\left(\arccos(\varphi_L)\right), \qquad
\forall c\in\mathcal C,\; t\in\mathcal T . \label{67}
\end{equation}
The uncontrollable reactive demand is calculated as
\begin{equation}
q^\mathrm{UL}_{c,t}
=
p^\mathrm{UL}_{c,t}
\tan\!\left(\arccos(\varphi_{L})\right),
\qquad
\forall c\in\mathcal C,\; t\in\mathcal T .
\label{eq:lv-ul-q}
\end{equation}

\textbf{Heat-pump and thermal-comfort constraints}

For heat-pump households, the heat pump active power is constrained by
\begin{equation}
\underline p^\mathrm{HP}_{c}
\le
p^{\mathrm{HP}}_{c,t}
\le
\overline p^\mathrm{HP}_{c},
\qquad
\forall c\in\mathcal C^\mathrm{HP},\; t\in\mathcal T .
\label{69}
\end{equation}
Heat pumps are modelled as continuously modulating devices; therefore, the lower operating bound is set to zero. For customers without heat pumps,
\begin{equation}
p_{c,t}^\mathrm{HP}=0,\quad \forall c\in\mathcal{C}^\mathrm{noHP},\ t\in\mathcal{T}. \label{70}
\end{equation}
Reactive power of the heat pump is calculated as
\begin{equation}
q_{c,t}^\mathrm{HP}=p_{c,t}^\mathrm{HP}\tan\!\left(\arccos(\varphi_\mathrm{HP})\right),\quad \forall c\in\mathcal{C},\ t\in\mathcal{T}. \label{71}
\end{equation}
The indoor temperature of heat-pump customer $c$ follows the first-order thermal model:
\begin{equation}
\begin{aligned}
T_{c,t+1}^\mathrm{i}={}&T_{c,t}^\mathrm{i}
-\frac{K_c^\mathrm{Th}}{C_c^\mathrm{Th}}\left(T_{c,t}^{i}-T_t^\mathrm{o}\right)\Delta t
+\frac{\eta^\mathrm{HP}_c}{C_c^\mathrm{Th}}p_{c,t}^\mathrm{HP}\Delta t,
\end{aligned}
\label{72}
\end{equation}
for all $c\in\mathcal C^\mathrm{HP}$ and $t\in\mathcal T$. Here $C_c^\mathrm{Th}$ and $K_c^\mathrm{Th}$ are, respectively, the building thermal capacitance and thermal conductance. $T^\mathrm{o}_{t}$ is the outdoor temperature, and $\eta^{HP}_c$ converts heat-pump electrical power into useful heat input. 

The initial and terminal indoor-temperature conditions are
\begin{equation}
T^{i}_{c,1}=T^{i,0}_{c},
\qquad
T^{i}_{c,T+1}=T^{i}_{c,1},
\qquad
\forall c\in\mathcal C^{\mathrm{HP}},
\label{eq:indoor-temperature-boundary}
\end{equation}
where \(T^{i}_{c,1}\) and \(T^{i}_{c,T+1}\) denote the indoor
temperatures at the beginning and end of the scheduling horizon,
respectively, and \(T^{i,0}_{c}\) is the initial indoor-temperature
parameter of dwelling \(c\). A cyclic terminal condition is imposed so that the indoor temperature returns to its initial value, preventing heating demand from being shifted beyond the scheduling horizon.

Thermal comfort is enforced through time-dependent lower and upper temperature bounds:
\begin{equation}
\underline T_{c,t}
\le
T^\mathrm{i}_{c,t}
\le
\overline T_{c,t},
\qquad
\forall c\in\mathcal C^{\mathrm{HP}},\; t\in\mathcal T ,
\label{eq:lv-comfort}
\end{equation}
where $\underline T_{c,t}$ and $\overline T_{c,t}$ represent the temperature bounds based on customer comfort.

\textbf{Service constraints}

The total demand of the LV network is
\begin{equation}
P_{D,t}^\mathrm{LV}=\sum_{c=1}^{C}p_{D,c,t}. \label{75}
\end{equation}
During the ramping period, the total LV demand is required to respect the ramping-rate limit:
\begin{align}
& -r^\mathrm{down}\Delta t\leq P_{D,t+1}^\mathrm{LV} - P_{D,t}^\mathrm{LV} \leq r^\mathrm{up}\Delta t,\quad t\in\mathcal{T}^\mathrm{ramp}, \label{77}
\end{align}
where \(r^{\mathrm{down}}\) and \(r^{\mathrm{up}}\) denote the maximum allowable downward and upward ramping rates respectively. Let $\tau_s$ denote the first time interval of the service window, immediately after the ramping period. For $t \in \left\{ \tau_{s}, \tau_{s} + 1, \dots, \tau_{s} + \frac{T^\mathrm{MU}}{\Delta t}-1 \right\}$,
\begin{align}
P_{D,t}^\mathrm{base,LV} - P_{D,t}^\mathrm{LV} \geq 0.9 P_{t}^\mathrm{req}. \label{MU}
\end{align}
To avoid short flexibility delivery with limited value for system support, 
the service provider is required to maintain the contracted flexible capacity 
continuously for no less than the minimum utilisation duration 
$T^{\mathrm{MU}}$. Since the scheduling problem is formulated in discrete time 
with interval length $\Delta t$, this requirement corresponds to at least 
$\left\lceil T^{\mathrm{MU}}/\Delta t \right\rceil$ consecutive time intervals.

\textbf{Reported service-performance metrics}\label{reported-economic-and-service-performance-metrics}

The requested and delivered service energies are calculated as
\begin{align}
E^\mathrm{req} &= \sum_{t\in\mathcal{T}^\mathrm{ser}}P_{t}^\mathrm{req}\Delta t, \label{80}\\
E^\mathrm{del} &= \sum_{t\in\mathcal{T}^\mathrm{ser}}\left(P_{D,t}^\mathrm{base,LV}-P_{D,t}^\mathrm{LV}\right)\Delta t. \label{81}
\end{align}
The energy delivery ratio is
\begin{equation}
\rho=\frac{E^\mathrm{del}}{E^\mathrm{req}}. \label{82}
\end{equation}
The post-service rebound energy is defined as the accumulated positive deviation of the optimised demand from the baseline after the service window:
\begin{equation}
E^\mathrm{reb}=\sum_{t\in\mathcal{T}^\mathrm{post}}\max\left(P_{D,t}^\mathrm{LV}-P_{D,t}^\mathrm{base,LV},0\right)\Delta t. \label{83}
\end{equation}
The formulation above describes the DOE-constrained LV scheduling case. The unrestricted case is obtained by removing \eqref{61}, and the fixed-limit case is obtained by replacing \eqref{61} with fixed customer import/export limits, which is given by 
\begin{align}
-p^{\mathrm{fix}}\le p^\mathrm{inj}_{c,t}\le  p^{\mathrm{fix}}, \label{84}\\
-q^{\mathrm{fix}}\le q^\mathrm{inj}_{c,t}\le  q^{\mathrm{fix}}. \label{85}
\end{align}
\subsection{Ex-post verification and schedule refinement}
\label{subsec:versification}
Since the DOEs are constructed by convexifying a finite set of sampled feasible operating points and by marginalising system-level feasibility to individual customer connections, they do not provide a guarantee that all DOE-constrained schedules will be free from network violations. To mitigate this risk, an ex-post verification and schedule refinement procedure is incorporated into the proposed framework. After the LV aggregator obtains a tentative schedule, the DNO verifies the resulting customer-level active and reactive power trajectories using the detailed LV network model. If voltage violations are detected, the DNO generates additional corrective constraints for the affected time intervals and sends them back to the LV aggregator. The aggregator then re-solves the original LV scheduling problem.

Let \(\widehat{\mathbf{x}}_{t}\) denote the joint customer
active--reactive power injection vector obtained from the initial
LV scheduling problem:
\begin{equation}
\widehat{\mathbf{x}}_{t}
=
\left[
\widehat{p}_{1,t}^{\mathrm{inj}},
\widehat{q}_{1,t}^{\mathrm{inj}},
\ldots,
\widehat{p}_{C,t}^{\mathrm{inj}},
\widehat{q}_{C,t}^{\mathrm{inj}}
\right]^{\top}.
\label{eq:tentative-injection-vector}
\end{equation}

The DNO evaluates the tentative trajectory using the detailed
three-phase power-flow model. Let
\(\widehat v_{m,t}
=
V_{m,t}(\widehat{\mathbf{x}}_{t})\)
denote the voltage magnitude associated with node-phase index
\(m\) at time \(t\). The undervoltage and overvoltage sets are
defined as
\begin{equation}
\mathcal{U}_{t}
=
\left\{
m:
\widehat v_{m,t}<V^{\min}
\right\},
\qquad
\mathcal{O}_{t}
=
\left\{
m:
\widehat v_{m,t}>V^{\max}
\right\}.
\label{eq:voltage-violation-sets}
\end{equation}

If
\(\mathcal{U}_{t}\cup\mathcal{O}_{t}\neq\varnothing\),
the DNO estimates the local voltage sensitivities around
\(\widehat{\mathbf{x}}_{t}\) using central finite differences \cite{ref_fornberg, ref_derms_online}:
\begin{equation}
J_{m,k,t}
=
\frac{
V_{m,t}
\left(
\widehat{\mathbf{x}}_{t}
+
h_{k,t}\mathbf e_k
\right)
-
V_{m,t}
\left(
\widehat{\mathbf{x}}_{t}
-
h_{k,t}\mathbf e_k
\right)
}{
2h_{k,t}
},
\label{eq:central-finite-difference}
\end{equation}
where \(\mathbf e_k\) is the \(k\)-th unit vector,
\(k=1,\ldots,2C\), and \(h_{k,t}\) is the perturbation step.
In the implementation, \(h_{k,t}\) is set to \(1\%\) of the
available range of the corresponding active- or reactive-power
variable, with a lower bound of \(10^{-4}\) to avoid a zero denominator and unreliable sensitivity estimates caused by excessively small perturbations.

The local voltage approximation is 
\begin{equation}
V_{m,t}(\mathbf{x}_{t})
\approx
\widehat v_{m,t}
+
\mathbf j_{m,t}
\left(
\mathbf{x}_{t}
-
\widehat{\mathbf{x}}_{t}
\right),
\label{eq:local-voltage-approximation}
\end{equation}
where \(\mathbf{x}_{t}\) is the joint injection decision vector
in the refined LV scheduling problem.

For \(m\in\mathcal U_t\), imposing the lower voltage limit on
the local approximation gives
\begin{equation}
-\mathbf j_{m,t}\mathbf{x}_{t}
\leq
\widehat v_{m,t}
-
V^{\min}
-
\mathbf j_{m,t}\widehat{\mathbf{x}}_{t}.
\label{eq:undervoltage-corrective-cut}
\end{equation}

For \(m\in\mathcal O_t\), imposing the upper voltage limit gives
\begin{equation}
\mathbf j_{m,t}\mathbf{x}_{t}
\leq
V^{\max}
-
\widehat v_{m,t}
+
\mathbf j_{m,t}\widehat{\mathbf{x}}_{t}.
\label{eq:overvoltage-corrective-cut}
\end{equation}

The rows generated for all
\(m\in\mathcal U_t\cup\mathcal O_t\)
are stacked to form
\(\mathbf A_{t}^{\mathrm{corr}}\) and
\(\mathbf b_{t}^{\mathrm{corr}}\). Let
\[
\mathcal T^{\mathrm{viol}}
=
\left\{
t:
\mathcal U_t\cup\mathcal O_t\neq\varnothing
\right\}
\]
denote the set of affected time intervals. The LV aggregator
then re-solves its original scheduling problem once, subject to
the original asset, thermal-comfort, flexibility-service and DOE
constraints, together with
\begin{equation}
\mathbf A_{t}^{\mathrm{corr}}\mathbf{x}_{t}
\leq
\mathbf b_{t}^{\mathrm{corr}},
\qquad
\forall t\in\mathcal T^{\mathrm{viol}}.
\label{eq:corrective-constraints}
\end{equation}

\subsection{Generalisability}
\label{subsec:generalizability}

Although the flexibility service considered in this paper is a demand-reduction sustain service, where the LV aggregator reduces the LV demand relative to a baseline profile during a prescribed service window, the proposed DOE-based hierarchical coordination method is not restricted to this specific service product. The same framework can be adapted to other flexibility services by modifying only the service-related constraints.

The service-related part of the formulation is concentrated in the following constraints. At the MV level, the objective function \eqref{32} and soft service-target constraints \eqref{47}--\eqref{52} define the network need that triggers flexibility procurement. For a different service, these terms can be replaced or reweighted according to the corresponding network objective, such as import-limit management, reverse-power-flow mitigation, voltage support, or congestion relief. The relationship between the PCC flexibility request and the PCC power exchange should also be modified to reflect the service direction. For an active-power service, a generic delivered flexibility variable can be written as
\[
F^{\mathrm{del}}_t
=
\sigma
\left(
P^{\mathrm{base,LV}}_{D,t}
-
P^{\mathrm{LV}}_{D,t}
\right),
\]
where $\sigma=1$ represents demand reduction and $\sigma=-1$ represents demand increase or load absorption. Accordingly, the active PCC injection can be written as
\[
p^{\mathrm{PCC}}_t
=
\sigma P^{\mathrm{req}}_t
-
P^{\mathrm{base,LV}}_t .
\]
Thus, the demand-reduction service studied in this paper corresponds to $\sigma=1$, while a demand-increase service can be obtained by setting $\sigma=-1$ and reversing the service-level inequalities.

At the LV level, the objective function \eqref{57}, payment model \eqref{58}--\eqref{eq:actual-delivery}, and service constraints \eqref{75}--\eqref{MU} should be adjusted according to the market product. For a demand-reduction service, the actual delivery is defined as the reduction of aggregate LV demand relative to the baseline. For a demand-increase service, the actual delivery should instead be defined as the increase of aggregate LV demand relative to the baseline. In this case, the service constraint at the end of the ramping period changes from
\[
P^{\mathrm{LV}}_{D,\tau_s}
\le
P^{\mathrm{base,LV}}_{D,\tau_s}
-
0.9P^{\mathrm{req}}_{\tau_s}
\]
to
\[
P^{\mathrm{LV}}_{D,\tau_s}
\ge
P^{\mathrm{base,LV}}_{D,\tau_s}
+
0.9P^{\mathrm{req}}_{\tau_s}.
\]
Similarly, the ramping constraints should be modified according to whether the service requires demand reduction, demand increase, or tracking of a time-varying power target.

For tracking-based services, such as regulation or load-following services, the threshold-based delivery and payment constraints can be replaced by tracking-error constraints or a tracking objective, for example by minimising the deviation between the delivered flexibility and the requested trajectory. For availability-based services, the delivery-ratio constraints \eqref{eq:delivery-ratio} can be replaced by capacity-availability constraints, while activation constraints are applied only when the service is called. For reactive-power or voltage-support services, the same DOE interface can be used by replacing the active-power request with a reactive-power request and by defining the delivered service in terms of $q^{\mathrm{PCC}}_t$ or the reactive power change relative to a baseline. Since the PCC-level DOE is defined in the active-reactive power plane, it naturally supports such active-reactive service adaptations. If additional flexible resources are considered, such as electric vehicles, batteries, or thermal storage, only the corresponding device constraints need to be added to the LV-level problem. Therefore, the proposed framework provides a general flexibility service structure.
\section{Case study}\label{sec:case-study}
\subsection{MV network configuration}

\begin{figure*}[pos=t]
  \centering

  \begin{subfigure}[t]{0.90\textwidth}
    \centering
    \includegraphics[width=\linewidth]
    {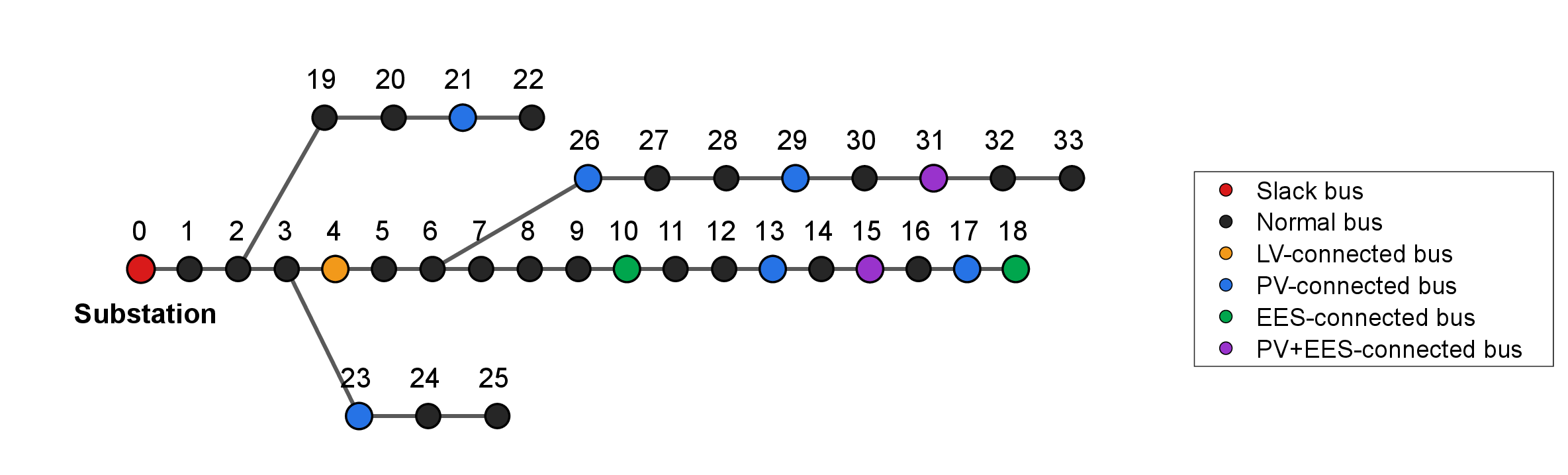}
    \caption{Modified IEEE 33-bus MV distribution network.}
    \label{fig:mv_network}
  \end{subfigure}

  \vspace{0.6em}

  \begin{subfigure}[t]{0.90\textwidth}
    \centering
    \includegraphics[width=\linewidth]
    {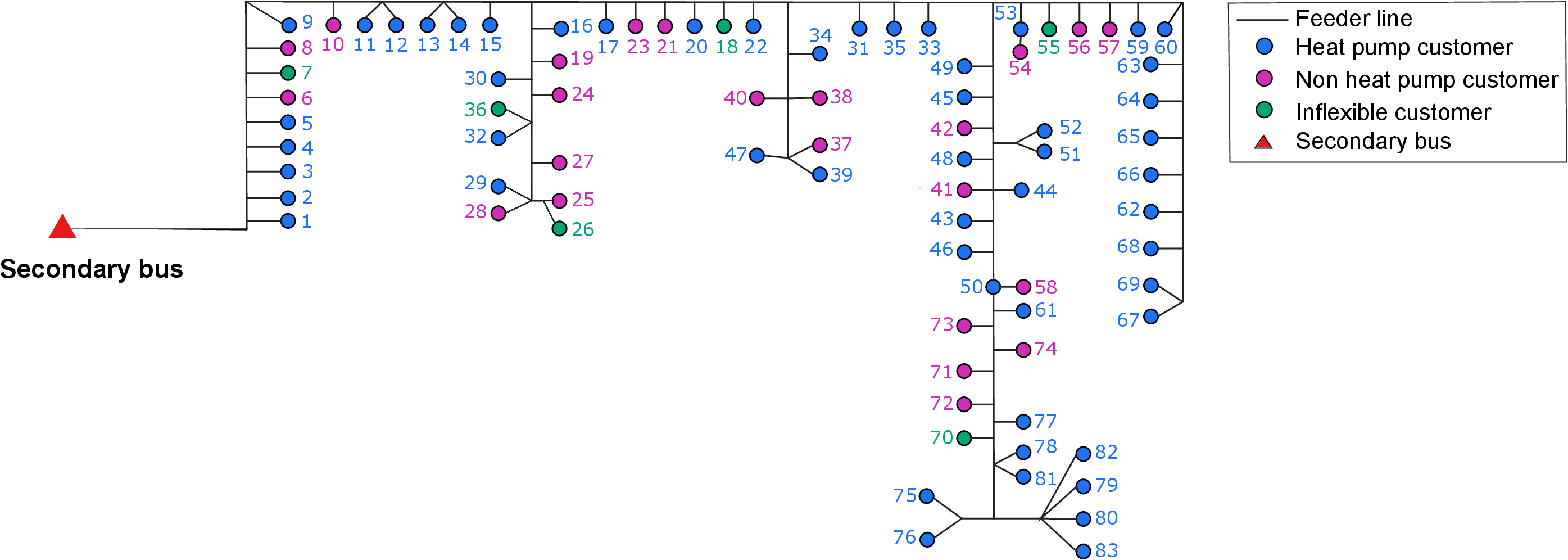}
    \caption{ENWL-based LV radial feeder with 83 residential customers.}
    \label{fig:lv_network}
  \end{subfigure}

  \caption{Integrated MV--LV test system used in the case study:
  (a) the modified IEEE 33-bus MV distribution network; and
  (b) the ENWL-based LV radial feeder with 83 residential customers.}
  \label{fig:integrated_networks}
\end{figure*}

The proposed framework is validated on a modified IEEE 33-bus medium-voltage (MV) distribution network coupled with a British low-voltage (LV) network. The corresponding network structures are shown in Fig.~\ref{fig:mv_network} and Fig.~\ref{fig:lv_network}.

In the MV network, Bus 0 is defined as the slack bus. Distributed generation (DG) units are connected at Buses 13, 15, 17, 21, 23, 26, 29, and 31, while electrical energy storage systems (EESs) are installed at Buses 10, 15, 18, and 31. Bus 4 is connected to an LV feeder supplying 83 residential customers, whereas the remaining buses are represented as aggregated loads. The load data are obtained from \cite{ref31}.

The EES parameters are adopted from \cite{ref2}. The charging and discharging efficiencies are set to \(\eta^\mathrm{ch}_s\) = 90\%, and \(\eta^\mathrm{dch}_s\) = 90\%. The self-discharge rate is set to $\lambda^{sd}=0.001$ per time interval. The initial energy levels of the EES units at Buses 10, 15, 18, and 31 are {[}64, 70, 64, 70{]} kWh. The charging and discharging power limits are defined as \(\overline P^\mathrm{ch}_{s}\) = 80~kW, \(\overline P^\mathrm{dch}_{s}\) = 80~kW. The energy capacity limits are \(\underline E_{s}\) = 64~kWh and \(\overline E_{s}\) = 320~kWh. The voltage magnitude limits of the MV network are set to 0.94 p.u. and 1.06 p.u. \cite{ref35}.
\subsection{LV network and customer modelling}

The LV network is derived from the ENWL distribution test system \cite{ref33}. It supplies electricity to 83 single-phase residential customers distributed along one radial feeder. A nominal voltage level of 0.4~kV is adopted for the LV network, with statutory voltage limits of +10\% and -6\% \cite{ref32}. To improve computational efficiency, the number of lines in the original LV model is reduced while preserving the electrical characteristics relevant to the OPF analysis \cite{ref34}.

Approximately 10\% of households (8 out of 83) are assumed to be equipped with rooftop photovoltaic (PV) systems. The LV feeder comprises 54 heat-pump customers, 23 non-heat-pump customers with shiftable loads, and 6 inflexible customers, as illustrated in Fig. 4(b). For shiftable loads, which are mainly resistive and inductive, the power factor is assumed to be $\varphi_{\mathrm{L}}$ = 0.95 (lagging) for all households. For heat-pump customers, the rated power of HP units ranges from 0 kW to 5 kW with a power factor of $\varphi_{\mathrm{HP}}$ = 0.95 (lagging). The outside temperature data are obtained from historical weather records for Manchester in February \cite{ref_weather_visualcrossing}. Building thermal parameters are taken from \cite{ref29}. The initial indoor temperature is set to
\(T^{i,0}_{c}=20\,^{\circ}\mathrm{C}\) for all
heat-pump-equipped dwellings.
\subsection{Load and PV profile allocation}

Residential demand and PV generation profiles are taken from profile pools containing 100 load profiles and 100 PV profiles, respectively \cite{ref34}. Normalised demand profiles are randomly assigned to households using a uniform permutation without replacement.

PV adoption is determined by randomly selecting households without replacement. For households equipped with PV systems, generation profiles are sampled independently from the PV profile pool with replacement. Given the limited geographical extent of the LV feeder, PV generation profiles are assumed to follow similar temporal patterns across customers, while their magnitudes may differ according to the assigned PV ratings. Each PV inverter is assumed to have a rated capacity 10\% higher than the corresponding PV active power rating, with a power factor limit of 0.95.
\subsection{Simulation platform and computational performance}

The proposed framework is implemented in MATLAB on a desktop computer equipped with an Intel Core i7-8550U processor running at 1.80~GHz and 16~GB RAM. Three-phase load flow simulations are carried out in OpenDSS \cite{ref36}. The optimisation problems are formulated using the YALMIP toolbox \cite{ref37} and solved with the Gurobi solver \cite{ref38}. Convex-hull construction and half-space conversion are implemented
using the MPT3 toolbox \cite{ref40}. In accordance with the ENWL flexibility service procurement statement \cite{ref39}, a sampling interval of 15 minutes is adopted. Dynamic operating envelopes are generated using Latin hypercube sampling. Following the coefficient-of-variation-based stopping criterion used in previous LHS-based DOE studies \cite{ref16,ref18}, $N_\mathrm{LHS}=1000$ samples are generated in the LHS search space, and 1000 three-phase load flow simulations are performed at each time step to determine the feasible operating regions of households. The choice of $N_{\mathrm{LHS}}=1000$ reflects a trade-off between DOE boundary accuracy and computational burden. 

The DOE construction for a 24-hour scheduling horizon, corresponding to 96 time steps with 1000 samples per time step, required approximately 9.16~min. Of this runtime, 8.21~min were associated with power-flow evaluation and feasibility screening, and 2.16~s were required for convex-hull and half-space conversion. The MV-level optimisation and the LV-level optimisation were solved in 2.096~s and 5.853~s, respectively. The ex-post OpenDSS verification of the resulting LV operating trajectory over 96 time intervals required 0.946 s. The refinement procedure requires an end-to-end computation time of 14.422~s. The main computational burden of the proposed framework is therefore associated with the DOE construction stage, which requires repeated power-flow simulations to identify feasible operating points. This process is performed offline. The MV-level optimisation is formulated as a mixed-integer second-order cone programming problem, while the LV-level optimisation is a piecewise-linear problem. Both optimisation problems are solved efficiently using commercial solvers.

\subsection{Flexibility service setup}

The case study considers an active-power demand-reduction schedule utilisation service. As the name implies, it is typically designed to operate according to a predetermined schedule, with a contracted capacity to ensure that the required level of flexibility is available during
specific periods. The scheduling horizon is 24 h with \(T=96\) intervals and \(\Delta t=0.25\) h. The service window extends from 17:30 to 20:30 and comprises twelve 15-min intervals. The preceding 15-min interval is used as the ramping period.

The baseline \(P^{\mathrm{base},LV}_t\) is defined as the no-service net active-power demand at the PCC, obtained by subtracting residential PV generation from the aggregate baseline household demand, with LV feeder losses neglected. The baseline is constructed with reference to the residential demand profile assumptions in \cite{ref_dfes_customer_behaviour}.

\begin{table}[width=\linewidth,cols=3,pos=h]
\caption{Key flexibility-service settings used in the case study.}
\label{tab:flex_service_settings}
\centering
\footnotesize
\begin{tabular*}{\tblwidth}{
@{}p{0.40\linewidth}
@{\extracolsep{\fill}}p{0.20\linewidth}
p{0.32\linewidth}@{}
}
\toprule
Item & Symbol & Value \\
\midrule

Service product 
& -- 
& Sustain service \\

Scheduling resolution 
& $\Delta t$ 
& 0.25 h \\

Service window 
& $\mathcal{T}^{\mathrm{ser}}$ 
& 17:30--20:30 \\

Ramping period 
& $\mathcal{T}^{\mathrm{ramp}}$ 
& 17:15--17:30 \\

Utilisation payment rate 
& $\mu$ 
& \pounds 74.2/MWh \\

Grace factor 
& $G_f$ 
& 0.05 \\

Minimum delivery threshold 
& $L_d$ 
& 0.617 \\

Minimum utilisation duration 
& $T^{\mathrm{MU}}$ 
& 30 min \\

Substation service target 
& $B^{\mathrm{service}}$ 
& 3.15 MW \\

Voltage service target 
& $V^{\mathrm{service}}$ 
& 0.96 p.u. \\

Substation import limit 
& $B^{\mathrm{import}}$ 
& 3.5 MW \\

Substation export limit 
& $B^{\mathrm{export}}$ 
& $-1.0$ MW \\

\bottomrule
\end{tabular*}
\end{table}

\subsection{Results}
\label{sub:results}
\subsubsection{Node-level comparison for a representative end-of-feeder household}

\begin{figure*}[pos=t]
  \centering
  \includegraphics[width=0.9\textwidth]{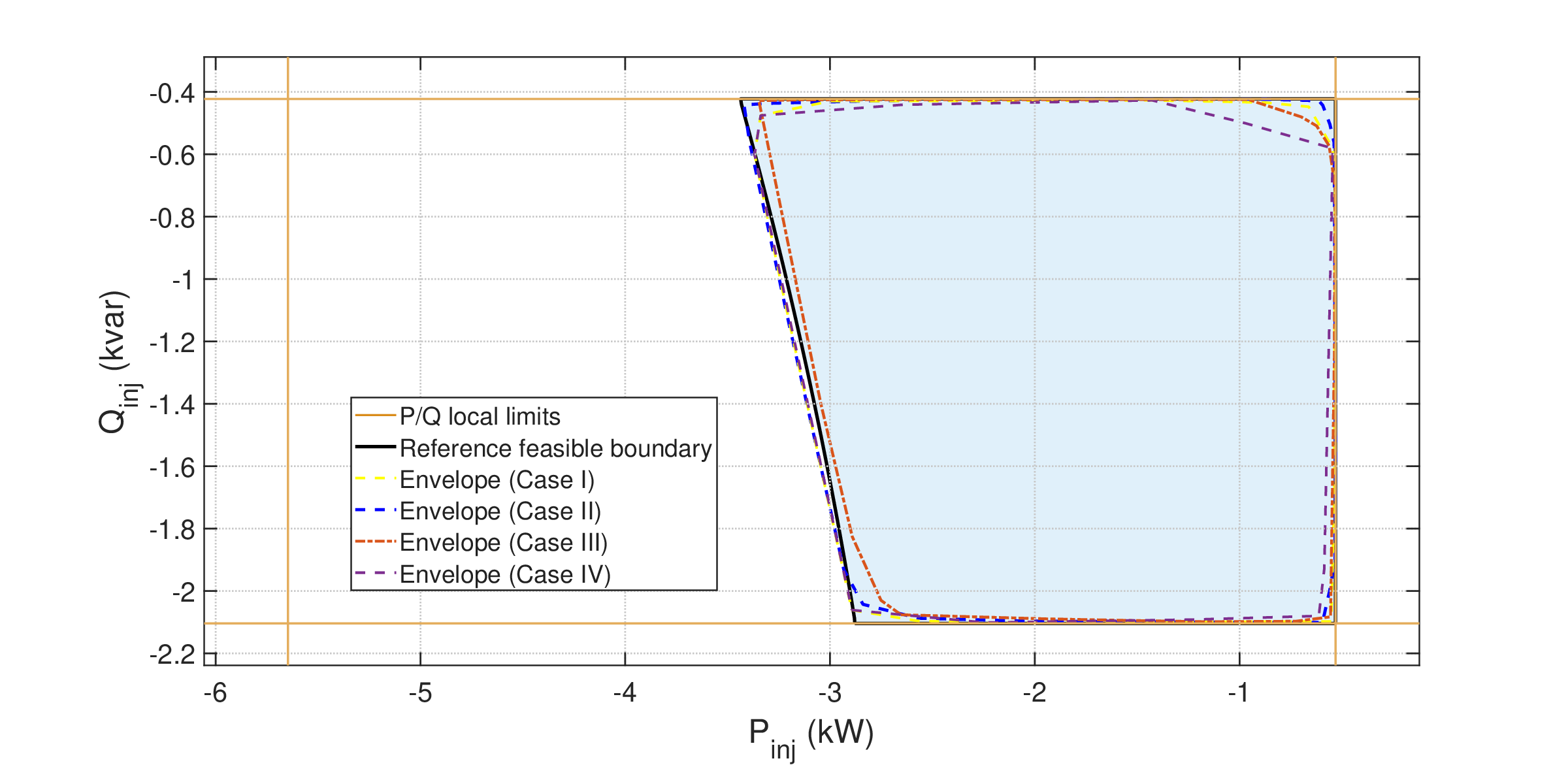}
  \caption{Comparison of the reference feasible boundary and the generated operating envelopes for Node 75 under four cases.}
  \label{fig:node75-envelope}
\end{figure*}

Fig.~\ref{fig:node75-envelope} compares the reference feasible boundary with the envelopes generated under four cases: Case I (1000 samples, \(V_{\min} \geq 0.94\)), Case II (3000 samples, \(V_{\min} \geq 0.94\)), Case III (1000 samples, \(V_{\min} \geq 0.9402\)), and Case IV (300 samples, \(V_{\min} \geq 0.940\)). Node 75 is selected as a representative end-of-feeder household because it exhibits the smallest voltage margin under the stressed background operating point. For this comparison, the active and reactive power injections of all other households are held at their baseline values, while those of Node 75 are varied. The same background operating conditions are applied to both the reference feasible region and the sampled envelopes.

\begin{table}[width=\linewidth,cols=5,pos=h]
\caption{Horizontal boundary error metrics for different operating envel\-opes.}
\label{tab:horizontal-error-node75}
\centering
\footnotesize
\begin{tabular*}{\tblwidth}{@{} LCCCC @{}}
\toprule
Case 
& \shortstack{$\mathrm{NMAE}_{\mathrm{out}}$\\(\%)} 
& \shortstack{$\mathrm{NMAE}_{\mathrm{in}}$\\(\%)} 
& \shortstack{$\mathrm{NMaxAE}_{\mathrm{out}}$\\(\%)} 
& \shortstack{$\mathrm{NMaxAE}_{\mathrm{in}}$\\(\%)} \\
\midrule
Case I   & 0.8751 & 1.2187 & 1.2395 & 60.5409 \\
Case II  & 0.9597 & 0.8201 & 1.3214 & 49.0665 \\
Case III & 0.0000  & 1.6293 & 0.0000  & 45.6084 \\
Case IV  & 0.7801 & 3.6126 & 1.1010 & 67.8856 \\
\bottomrule
\end{tabular*}
\end{table}

\begin{table}[width=\linewidth,cols=5,pos=h]
\caption{Vertical boundary error metrics for different operating envel\-opes.}
\label{tab:vertical-error-node75}
\centering
\footnotesize
\begin{tabular*}{\tblwidth}{@{} LCCCC @{}}
\toprule
Case 
& \shortstack{$\mathrm{NMAE}_{\mathrm{out}}$\\(\%)} 
& \shortstack{$\mathrm{NMAE}_{\mathrm{in}}$\\(\%)} 
& \shortstack{$\mathrm{NMaxAE}_{\mathrm{out}}$\\(\%)} 
& \shortstack{$\mathrm{NMaxAE}_{\mathrm{in}}$\\(\%)} \\
\midrule
Case I   & 4.5808 & 0.7197 & 6.4771 & 11.1523 \\
Case II  & 4.8250 & 0.5749 & 6.7256 & 9.4308 \\
Case III & 0.0000  & 1.7112 & 0.0000  & 27.4838 \\
Case IV  & 4.0832 & 2.2181 & 5.8485 & 88.2960 \\
\bottomrule
\end{tabular*}
\end{table}

Tables~\ref{tab:horizontal-error-node75} and~\ref{tab:vertical-error-node75} report the horizontal and vertical boundary error metrics. Under the same feasibility threshold, Case IV performs worst, with the largest inward errors in both directions. This outcome shows that 300 samples are insufficient to represent the reference feasible boundary accurately. Increasing the sample number from 1000 (Case I) to 3000 (Case II) yields only minor improvements, as most additional samples fall inside the feasible region rather than near the boundary and corner points that determine the envelope shape. Moreover, increasing samples may cause the generated envelope to deviate further from the non-convex side of the reference feasible boundary, thereby increasing outward error. However, because the degree of non-convexity in the reference feasible region is relatively small, the outward errors remain at a similar level.

In Case III, no outward errors are observed, indicating that the envelope no longer extends beyond the reference feasible boundary. This is achieved by tightening the feasibility threshold, which shifts the accepted operating region inward. Therefore, the resulting inward boundary error should be interpreted mainly as conservativeness caused by the tightened threshold rather than sampling insufficiency.

Overall, tightening the feasibility threshold can reduce outward boundary errors and increase envelope conservativeness. Increasing the sample number provides limited benefit once a moderate sample size is reached. 
\subsubsection{System-wide validation across all households}

\begin{figure*}[pos=t]
  \centering
  \includegraphics[width=0.92\textwidth]{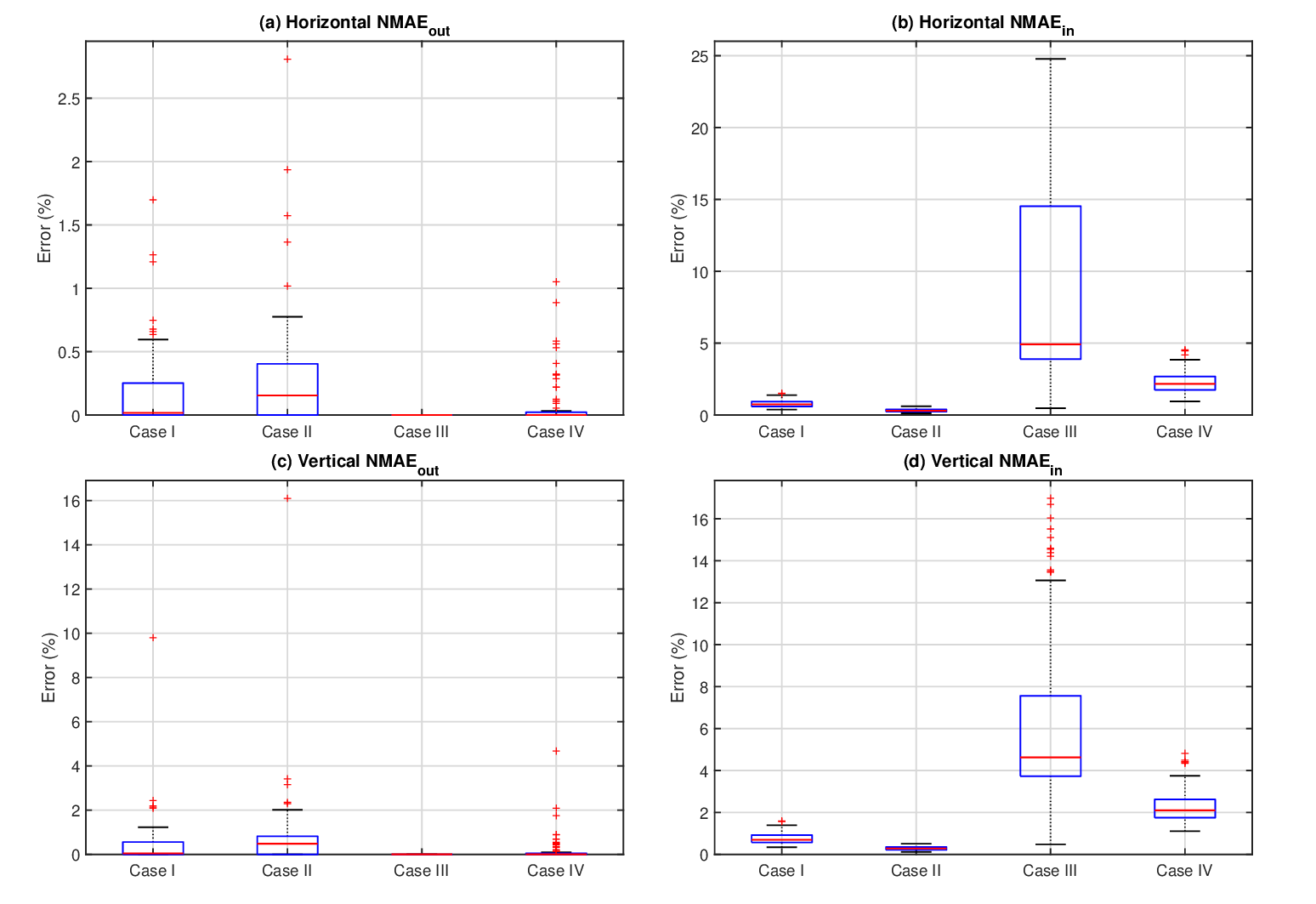}
  \caption{Distribution of boundary error metrics across all nodes under the four cases.}
  \label{fig:systemwide-errors}
\end{figure*}

\begin{table*}[width=\textwidth,cols=6,pos=t]
\caption{Median and 95th-percentile boundary errors across all nodes for the four cases.}
\label{tab:system-wide-error}
\centering
\footnotesize
\begin{tabular*}{\tblwidth}{@{} LLCCCC @{}}
\toprule
Case & Direction 
& \shortstack{Median $\mathrm{NMAE}_{\mathrm{out}}$\\ (\%)} 
& \shortstack{Median $\mathrm{NMAE}_{\mathrm{in}}$\\ (\%)} 
& \shortstack{P95 $\mathrm{NMaxAE}_{\mathrm{out}}$\\ (\%)} 
& \shortstack{P95 $\mathrm{NMaxAE}_{\mathrm{in}}$\\ (\%)} \\
\midrule
Case I   & Horizontal & 0.0164 & 0.7414 & 1.1823 & 33.8271 \\
Case I   & Vertical   & 0.0454 & 0.6944 & 3.5362 & 23.9515 \\
Case II  & Horizontal & 0.1545 & 0.2961 & 1.7434 & 12.7280 \\
Case II  & Vertical   & 0.4821 & 0.2814 & 3.4894 & 7.5931  \\
Case III & Horizontal & 0.0000 & 4.9186 & 0.0000 & 78.1857 \\
Case III & Vertical   & 0.0000 & 4.6226 & 0.0000 & 96.7915 \\
Case IV  & Horizontal & 0.0000 & 2.1659 & 0.9228 & 64.4123 \\
Case IV  & Vertical   & 0.0000 & 2.1002 & 1.5641 & 59.6309 \\
\bottomrule
\end{tabular*}
\end{table*}

Fig.~\ref{fig:systemwide-errors} and Table~\ref{tab:system-wide-error} extend the analysis to all households in the feeder. The boxplots show that the main trade-off observed at Node 75 is also present at system level.

Among Cases I, II and IV, which share the same feasibility threshold, Case II achieves the lowest median inward errors, with median NMAE\textsubscript{in} values of 0.296\% horizontally and 0.281\% vertically, and the lowest 95th-percentile NMaxAE\textsubscript{in} values of 12.73\% and 7.59\%, respectively. Increasing the sample number from 300 to 1000 reduces the 95th-percentile NMaxAE\textsubscript{in} by 30.59 and 35.68 percentage points horizontally and vertically, respectively. A further increase to 3000 samples yields additional reductions of 21.10 and 16.36 percentage points, although these absolute reductions are smaller than those achieved when increasing the sample number from 300 to 1000. However, from 300 to 1000 samples, both the median NMAE\textsubscript{out} and the 95th-percentile NMaxAEout increase in the horizontal and vertical directions. With a further increase to 3000 samples, the median NMAE\textsubscript{out} continues to increase in both directions, while the 95th-percentile NMaxAE\textsubscript{out} increases horizontally but decreases slightly vertically. These results indicate that increasing the sample number substantially reduces inward errors but does not consistently reduce outward errors, which may even increase with additional sampling.

Case IV confirms the effect of insufficient sampling. With only 300 samples, the median NMAE\textsubscript{in} increases to 2.17\% horizontally and 2.10\% vertically, while the 95th-percentile NMaxAE\textsubscript{in} rises sharply to 64.41\% and 59.63\%, respectively. This shows that sparse sampling leads to substantial inward bias and poor boundary representation across the feeder.

Case III exhibits a different behaviour. By tightening the feasibility threshold, no outward errors are observed, with both median NMAE\textsubscript{out} and 95th-percentile NMaxAE\textsubscript{out} reduced to zero in both directions. However, this comes at the expense of the largest inward errors among all cases, with median NMAE\textsubscript{in} values of 4.92\% horizontally and 4.62\% vertically, and 95th-percentile NMaxAE\textsubscript{in} values of 78.19\% and 96.79\%, respectively. Hence, Case III provides the most conservative DOE estimates, but also the strongest loss of usable flexibility.

Overall, the system-wide results show that increasing the sample number can reduce sampling insufficiency; however, the absolute improvement diminishes with additional sampling, while outward errors are not consistently reduced and may even increase. Although convex-hull approximation may include infeasible points, the system-wide outward error remains limited, with the 95th-percentile \(\mathrm{NMaxAE}_{out}\) not exceeding \(3.54\%\) across the horizontal and vertical directions in the 1000-sample case without threshold tightening. Furthermore, the feasibility threshold acts as a conservative margin to mitigate convexification-related outward errors, at the expense of reduced usable flexibility. As an additional feasibility safeguard, the DNO can further verify the specific operating trajectory through ex-post power-flow simulation.

\subsubsection{Optimisation results of MV distribution network}

This section evaluates the MV-level optimisation results under two operating conditions: passive operation and coordinated MV--LV operation. In the passive case, the LV feeder is treated as an uncontrollable demand and no flexibility request is issued. In the coordinated MV--LV case, the DNO optimises MV-side resources and requests flexibility from the LV network through the MV--LV interface while respecting the PCC operating envelope. The purpose of this comparison is to evaluate the combined effects of MV-side resource scheduling and requested LV flexibility on MV network operation, and to determine the flexibility request subsequently passed to the LV aggregator. The MV-level results presented in this section are based on the PCC power exchange determined by the MV optimiser. The final LV schedule is independently verified through the ex-post three-phase power-flow analysis described in Section \ref{sec:corrective}.

\begin{figure*}[pos=t]
  \centering
  \includegraphics[width=0.92\textwidth]{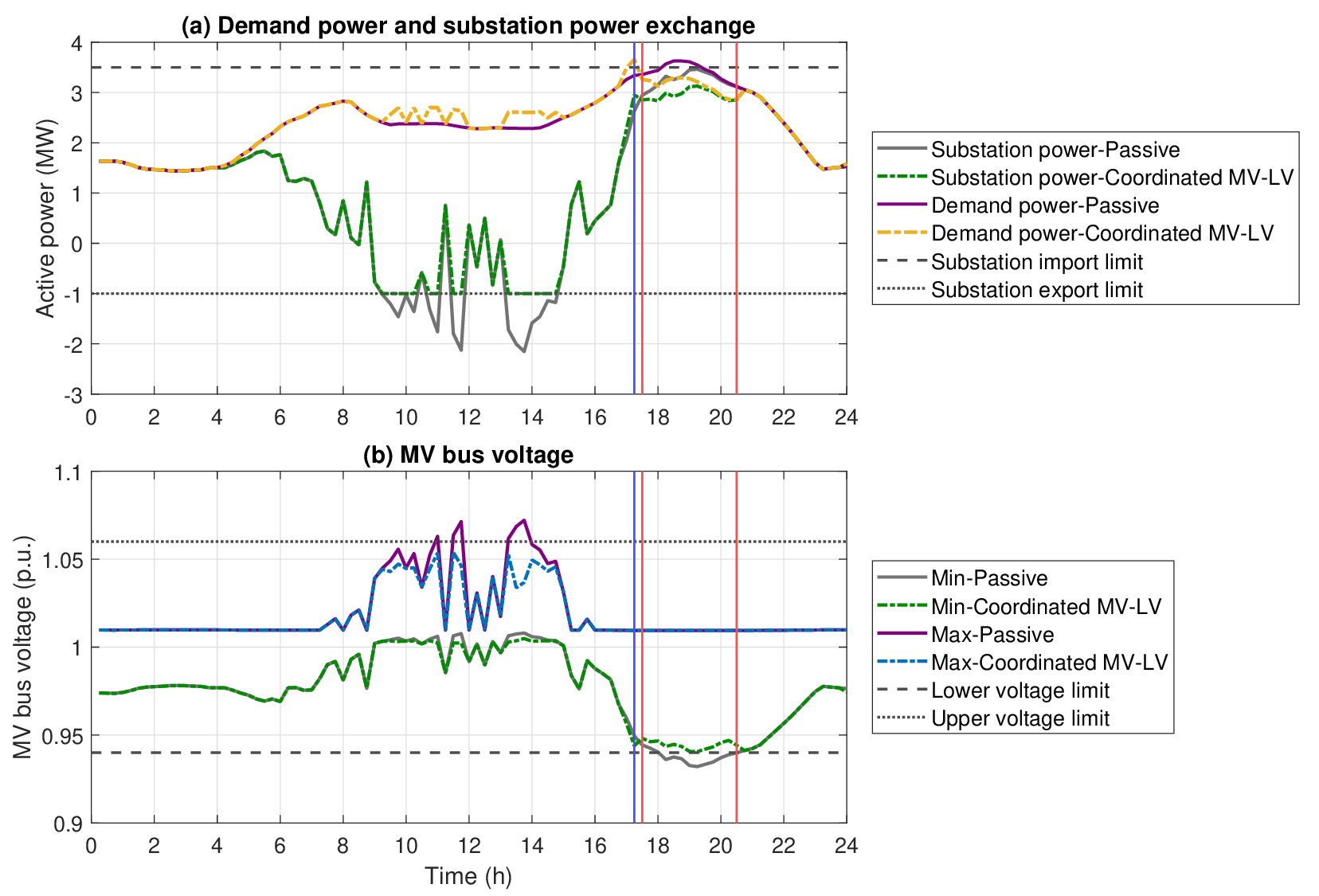}
  \caption{MV-level network operating profiles under passive and coordinated MV--LV operation: (a) substation active power with import/export limits; (b) MV voltage profile with statutory voltage limits.}
  \label{fig:mv-profiles}
\end{figure*}

Fig.~\ref{fig:mv-profiles} shows the MV network operating profiles under the two cases. Under passive operation, the substation power exchange violates the operating limits, mainly due to excessive reverse power flow during periods of high renewable generation and low net demand. This is reflected in Table~\ref{tab:mv-security-duplicate}, where the minimum substation power reaches $-2.153$~MW and the substation-limit violation duration is 4~h. In addition, the daily minimum MV voltage falls to 0.932~p.u., which is below the statutory lower limit of 0.94~p.u.

By contrast, under coordinated MV--LV optimisation, no MV substation-limit or voltage-limit violations are observed in the studied case. The maximum substation power is reduced from 3.465~MW to 3.130~MW, while the minimum substation power is constrained to $-1.000$~MW. The substation-limit violation duration is therefore reduced from 4~h to zero. The minimum MV voltage is also improved from 0.932 p.u. to 0.941 p.u., which restores the MV network to within the statutory voltage range. These results indicate that, under the studied operating condition, the planned MV-level schedule satisfies the specified substation and voltage limits through the coordinated scheduling of MV-side resources and the requested LV flexibility.

\begin{figure}[pos=t]
  \centering
  \includegraphics[width=0.90\columnwidth]{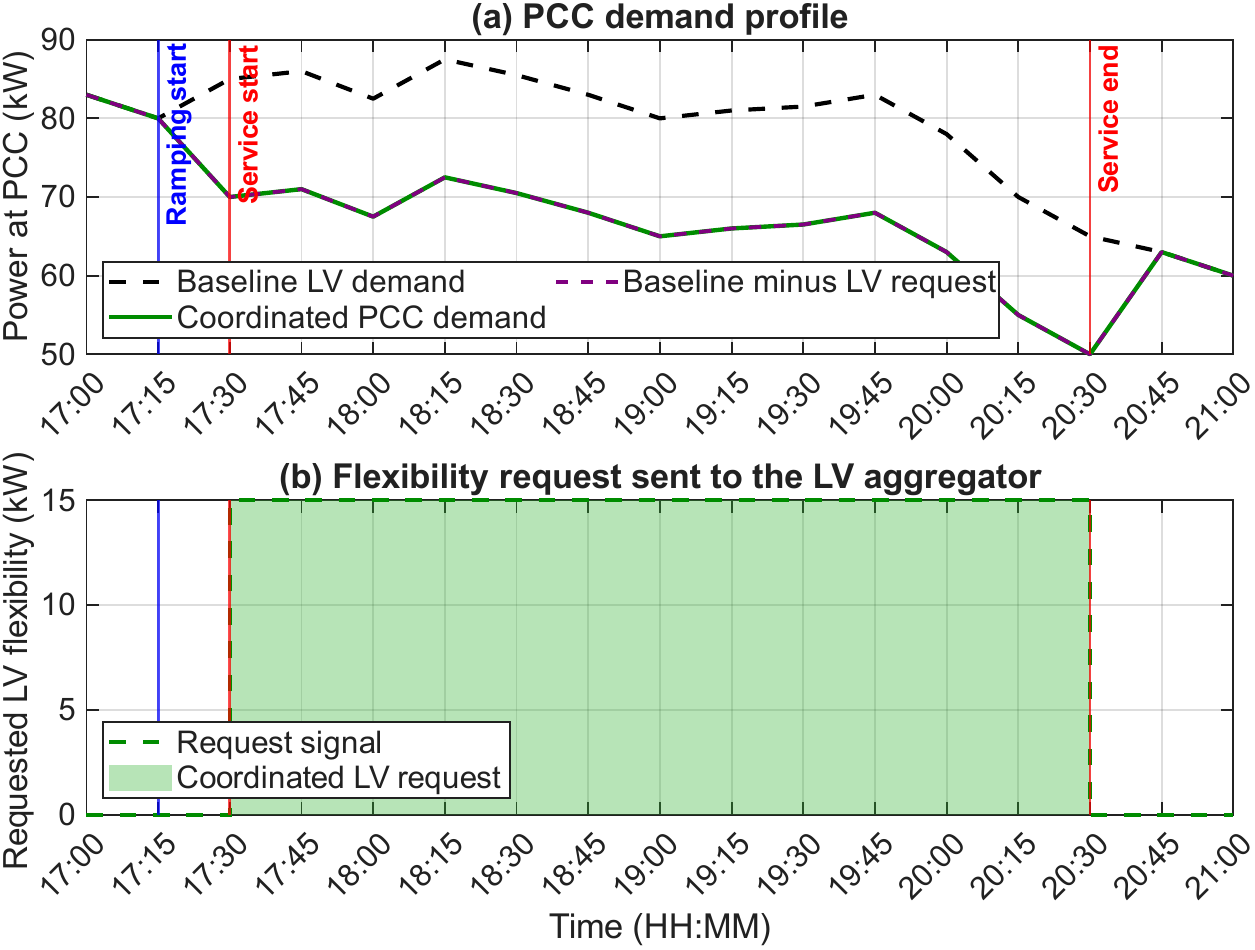}
  \caption{MV--LV interface response under coordinated operation: (a) demand power at the MV--LV interface; (b) LV flexibility request signal issued by the DNO.}
  \label{fig:mvlv-interface}
\end{figure}

\begin{table*}[width=\textwidth,cols=6,pos=t]
\caption{MV network security performance under passive and coordinated operation.}
\label{tab:mv-security-duplicate}
\centering
\footnotesize
\begin{tabular*}{\tblwidth}{@{} LCCCCC @{}}
\toprule
Case 
&\shortstack{Max substation power\\(MW)}  
&\shortstack{Min substation power\\(MW)}  
&\shortstack{Substation-limit\\violation duration\\(h)}
&\shortstack{ Min MV voltage\\(p.u.)}
&\shortstack{ Max MV voltage\\(p.u.)} \\
\midrule
Passive & 3.465 & $-2.153$ & 4.000 & 0.932 & 1.072 \\
Coordinated MV--LV & 3.130 & $-1.000$ & 0.000 & 0.941 & 1.055 \\
\bottomrule
\end{tabular*}
\end{table*}
Table~\ref{tab:soft-service-target-performance} reports the soft service-target performance under passive and coordinated MV--LV operation. For clearer interpretation, Table~\ref{tab:soft-service-target-performance} reports the maximum voltage-magnitude shortfall, calculated as
$\Delta V_{\max}=V^{\mathrm{service}}-
\sqrt{(V^{\mathrm{service}})^2-s^{\max}}$,
where $s^{\max}$ is the maximum squared-voltage
shortfall. In the passive case, the MV network exhibits a maximum substation target exceedance of 314.75 kW and an accumulated substation service stress of 406.38 kWh during the service window. Without flexibility coordination, the substation import exceeds the soft service target for a sustained period. The passive case also shows a maximum voltage-magnitude shortfall of 0.0279 p.u., demonstrating that the desired voltage-magnitude target is not achieved at the most critical bus-time point.

By contrast, no substation-related soft service stress is observed under coordinated MV--LV optimisation in the studied case. Both the maximum substation target exceedance and the accumulated substation service stress are reduced to zero, showing that the coordinated operation successfully maintains the substation import within the soft service target. The maximum voltage-magnitude shortfall is also reduced from 0.028~p.u. to 0.019~p.u., corresponding to an improvement of approximately 32.143\%. However, the remaining voltage-magnitude shortfall indicates that the soft voltage target is not fully achieved at all buses and time intervals. Therefore, the soft service-target results show that the coordinated framework eliminates the substation service stress and reduces the voltage-magnitude shortfall, while explicitly quantifying the residual deviation from the desired voltage service target.
\begin{table*}[width=\textwidth,cols=4,pos=h]
\caption{Soft service-target performance under different MV operating cases.}
\label{tab:soft-service-target-performance}
\centering
\footnotesize
\begin{tabular*}{\tblwidth}{@{} LCCC @{}}
\toprule
Case 
& \shortstack{Max substation target excess\\(kW)}
& \shortstack{Max voltage-magnitude shortfall\\(p.u.)}
& \shortstack{Substation service stress\\(kWh)} \\
\midrule
Passive            & 314.753 & 0.028 & 406.382 \\
Coordinated MV--LV & 0      & 0.019 & 0      \\
\bottomrule
\end{tabular*}
\end{table*}

Fig.~\ref{fig:mvlv-interface} illustrates the MV--LV interface response. The coordinated case modifies the demand profile at the PCC by requesting flexibility from the LV feeder during the service window. The requested LV flexibility reaches a peak value of 15 kW, with a total requested energy of 45~kWh, as reported in Table~\ref{tab:mv-resource-utilisation}. This request signal is the operational interface between the DNO and the LV aggregator and is used as the common input for the LV-level optimisation cases analysed in Section~\ref{sec:lv-results}.

\begin{figure}[pos=t]
  \centering
  \includegraphics[width=0.92\columnwidth]{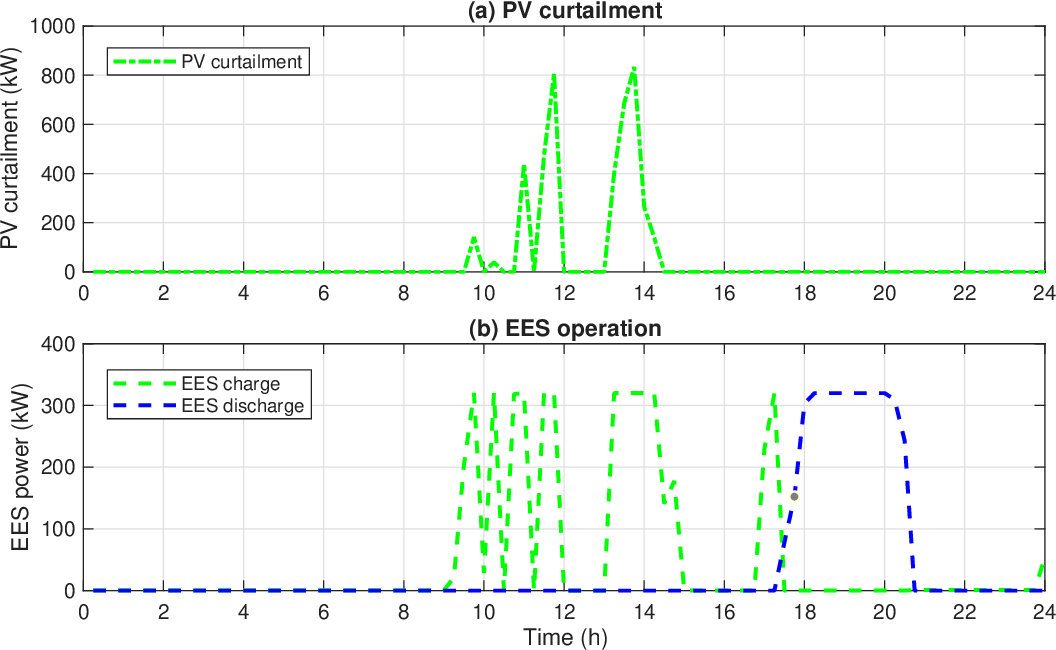}
  \caption{MV-side resource utilisation under coordinated operation: (a) PV curtailment; (b) EES charging and discharging power.}
  \label{fig:mv-resources}
\end{figure}

\begin{table*}[width=\textwidth,cols=6,pos=t]
\caption{MV-side resource utilisation and requested LV flexibility under passive and coordinated operation.}
\label{tab:mv-resource-utilisation}
\centering
\footnotesize
\begin{tabular*}{\tblwidth}{@{} LCCCCC @{}}
\toprule
Case
&\shortstack{PV curtailment\\(kWh)}  
&\shortstack{EES charge\\(kWh)}
&\shortstack{EES discharge\\(kWh)}
&\shortstack{Requested LV flexibility\\(kWh)}
&\shortstack{Peak LV request\\(kW)} \\
\midrule
Passive & 0.00 & 0.00 & 0.00 & 0.00 & 0 \\
Coordinated MV--LV & 1056.13 & 1182.41 & 911.71 & 45.00 & 15.00 \\
\bottomrule
\end{tabular*}
\end{table*}

Fig.~\ref{fig:mv-resources} and Table~\ref{tab:mv-resource-utilisation} further show how MV-side resources are utilised to support secure operation. 
In the passive case, no PV curtailment or EES action is applied, and the resulting operation exhibits both substation and voltage-limit violations. In the coordinated case, the schedule combines MV-side
PV curtailment and EES operation with flexibility requested from the LV network to keep the MV system within its specified operating limits and support the coordinated flexibility service. 

Over the scheduling horizon, PV curtailment reaches 1056.13~kWh, while the EES units charge 1182.41~kWh and discharge 911.71~kWh. By comparison, the LV flexibility request is 45~kWh with a peak of 15~kW. During approximately 09:00--15:00, the passive case is mainly affected by excessive power export at the substation and upper-voltage-limit violations under high PV generation. In the coordinated case, PV curtailment reduces the excess generation, while EES charging absorbs part of the surplus power, thereby helping to relieve both constraints. During the 17:30--20:30 service period, the dominant issue shifts to high substation import and associated voltage stress. In this period, EES discharging and the requested LV flexibility both contribute to reducing the required power import.

Overall, the MV-level results demonstrate that passive operation is insufficient to maintain secure network operation under the studied stressed condition. Under the studied operating condition, coordinated MV--LV optimisation reduces the observed substation-limit violation duration to zero, brings the MV voltage profile within the specified statutory limits, and generates a feasible LV flexibility request for downstream aggregator scheduling. The ability of the LV aggregator to deliver this request while maintaining LV network security is evaluated next.
\subsubsection{Optimisation results of LV distribution network}\label{sec:lv-results}

\begin{figure*}[pos=t]
  \centering
  \includegraphics[width=0.92\textwidth]{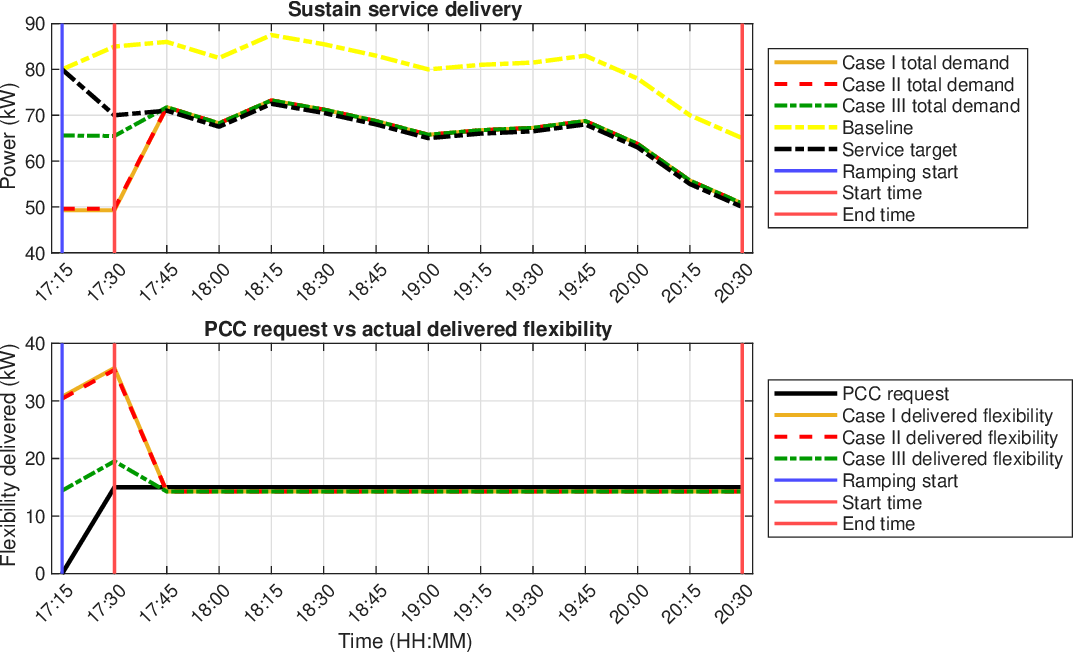}
  \caption{LV flexibility service delivery under the three aggregator-side optimisation cases: (a) total demand response relative to the baseline and requested service level; (b) PCC request and actual delivered flexibility during the service window.}
  \label{fig:lv-service}
\end{figure*}

\begin{figure}[pos=t]
  \centering
  \includegraphics[width=0.98\columnwidth]{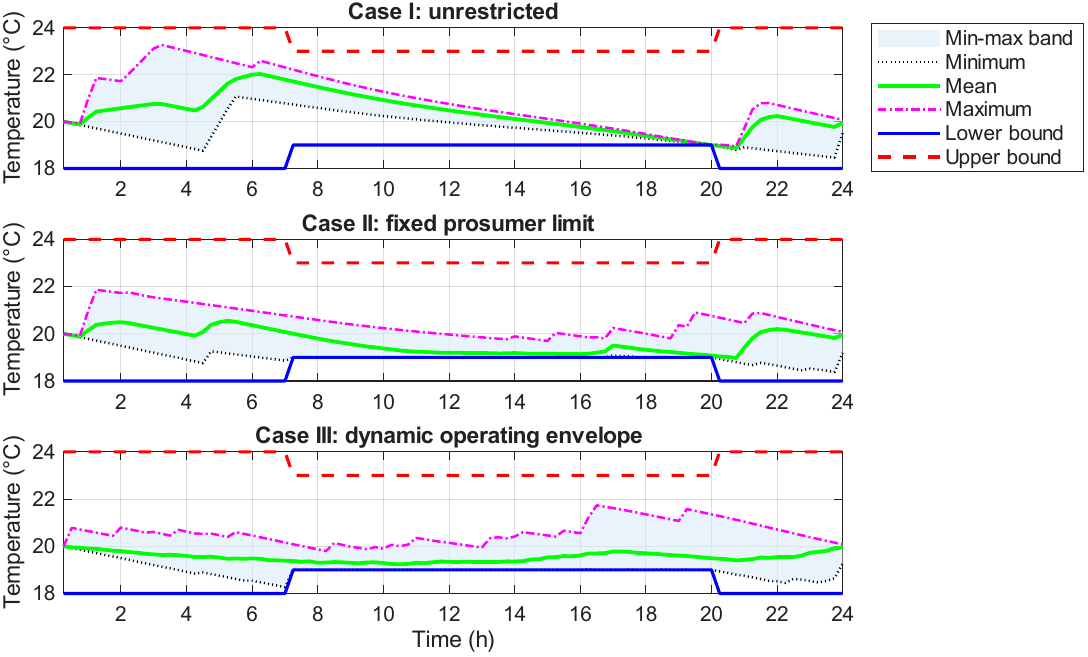}
  \caption{Indoor temperature evolution and comfort compliance under the three LV optimisation cases.}
  \label{fig:temperature}
\end{figure}

To evaluate the operational value of dynamic operating envelopes for LV-level flexibility provision, three aggregator-side optimisation cases are compared under the same MV flexibility request, baseline profile, customer allocation, and device parameters:
\begin{description}[noitemsep,leftmargin=*,widest={Case III:},labelsep=1em,font=\normalfont]
\item[Case I:] unrestricted optimisation;
\item[Case II:] optimisation subject to a fixed $\pm~6$ kW prosumer limit; and
\item[Case III:] optimisation subject to customer-specific DOEs and,
where required, one post-optimisation schedule-refinement step.
\end{description}
For Case II, a uniform fixed import/export limit of ±6 kW was selected based on an assessment of customer-level net active-power injection ranges and the feasibility of the LV scheduling problem under the considered operating conditions. This limit serves as a fixed-limit benchmark for comparison with the proposed customer-specific DOEs. The comparison in this subsection focuses on service delivery,
post-service rebound, and customer thermal comfort. For Case III,
the results reported in Fig.~\ref{fig:lv-service},
Table~\ref{tab:lv-delivery}, and Fig.~\ref{fig:temperature} correspond
to the final refined schedule. The initial and refined voltage-security
results are presented in Section~\ref{sec:corrective}.

\begin{table*}[width=\textwidth,cols=6,pos=t]
\caption{LV flexibility delivery performance under the three optimisation cases.}
\label{tab:lv-delivery}
\centering
\footnotesize
\begin{tabular*}{\tblwidth}{@{} LCCCCC @{}}
\toprule
Case
&\shortstack{Requested service energy\\(kWh)}
&\shortstack{Delivered service energy\\(kWh)}
&\shortstack{Delivery ratio\\(-)}
&\shortstack{Utilisation payment \\(\pounds)}
&\shortstack{Rebound energy\\(kWh)} \\
\midrule
Case I & 45.000 & 48.119 & 1.069 & 3.339 & 175.916 \\
Case II & 45.000 & 48.036 & 1.067 & 3.339 & 163.845 \\
Case III & 45.000 & 44.067 & 0.979 & 3.339 & 87.039 \\
\bottomrule
\end{tabular*}
\end{table*}

Fig.~\ref{fig:lv-service} shows the LV flexibility service delivery under the three cases, and Table~\ref{tab:lv-delivery} summarises the corresponding delivery metrics. For the requested service energy of 45~kWh, Case I delivers 48.119~kWh, corresponding to a delivery ratio of 1.069. Case II also over-delivers the service, with 48.036~kWh delivered and a delivery ratio of 1.067. By contrast, Case III delivers 44.067~kWh, corresponding to a delivery ratio of 0.979. Therefore, the unrestricted and fixed-limit cases provide slightly higher flexibility delivery, while the DOE-constrained case follows the requested service more conservatively.

Despite the differences in delivered energy, the utilisation payment remains the same in all three cases. This is because the adopted payment formulation caps the payment proportion, and all three cases remain within the range that receives the maximum utilisation payment. However, the rebound effect differs across the cases. Case I results in the largest rebound energy after service, equal to 175.916~kWh. Case II reduces the rebound to 163.845~kWh, while Case III further reduces it to 87.039~kWh. Although rebound energy is not explicitly constrained or included in the objective function, the customer-level DOEs restrict the admissible active–reactive power injections throughout the scheduling horizon, including the post-service period. When these constraints become binding, they can limit the additional demand that can be scheduled at individual customer connections, thereby contributing to the lower rebound observed in Case III.

The thermal response of heat-pump households is shown in Fig.~\ref{fig:temperature}. In all three cases, indoor temperatures remain within the prescribed comfort limits throughout the day. This confirms that flexibility provision is not achieved by violating customer thermal comfort constraints. Cases I and II exhibit larger temperature variations due to more aggressive pre-heating and load shifting, whereas Case III produces a more moderate thermal response. Therefore, the final refined DOE-constrained schedule preserves customer thermal comfort while avoiding excessive rebound after the service window.

\subsubsection{Ex-post verification and schedule refinement}\label{sec:corrective}

After each LV optimisation case, the resulting customer-level active and reactive power trajectories are reinserted into the OpenDSS LV feeder model for ex-post three-phase power-flow verification over the 96 time intervals. For Case III, Case III-initial denotes the tentative DOE-constrained schedule obtained before the refinement step, whereas Case III-refined denotes the schedule obtained after the refinement step. Although Case III-initial satisfies all individual customer-level DOE constraints, the detailed power-flow assessment identifies residual undervoltage violations at 06:15 and 20:45. Because the DOEs are derived by convexifying a finite set of sampled feasible operating points and by marginalising system-level feasibility to individual customer connections, satisfying all customer-level DOE constraints is not sufficient to guarantee joint network feasibility of the resulting aggregator schedule. The residual violations therefore demonstrate the need for ex-post verification of the complete operating trajectory and the refinement step. Based on the identified violations, the DNO generates active--reactive power corrective constraints for the affected intervals and sends them to the LV aggregator.

\begin{figure*}[pos=t]
  \centering
  \includegraphics[width=0.90\textwidth]{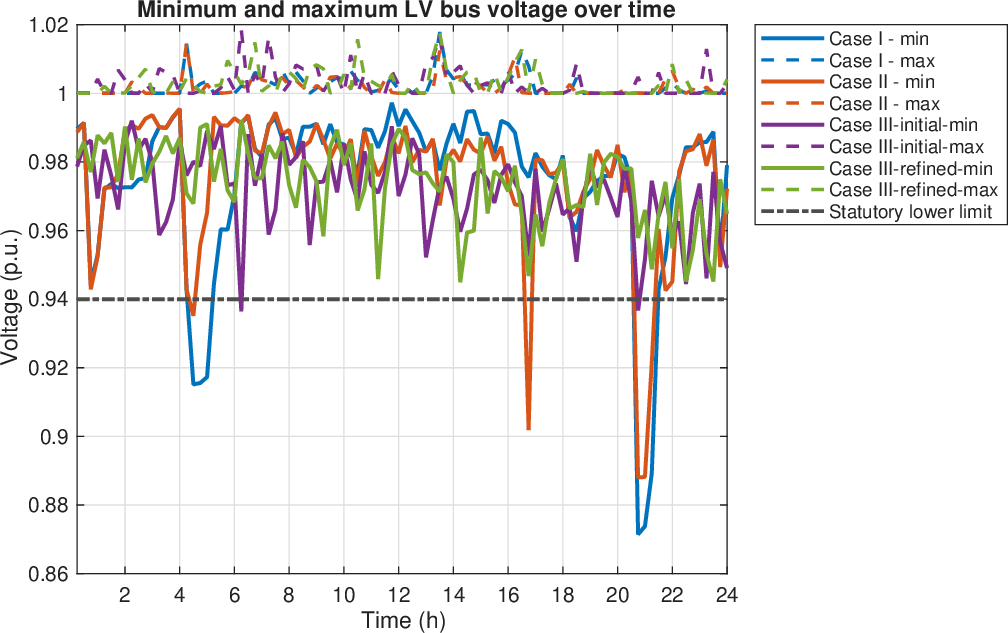}
  \caption{Minimum and maximum bus voltages over time.}
  \label{fig:lv-voltage}
\end{figure*}

\begin{table*}[width=\textwidth,cols=5,pos=t]
\caption{LV voltage security performance under Cases I and II and
before and after the refinement in Case III.}
\label{tab:lv-voltage-security}
\centering
\footnotesize
\begin{tabular*}{\tblwidth}{@{} LCCCCC @{}}
\toprule
Case 
&\shortstack{Daily minimum voltage\\(p.u.)}
&\shortstack{Voltage violation count\\(-)}
&\shortstack{Maximum violation depth\\(p.u.)}
&\shortstack{Violation duration\\(h)} \\
\midrule
Case I & 0.872 & 738 & 0.068 & 1.500 \\
Case II & 0.888 & 608 & 0.052 & 1.250 \\
Case III-initial & 0.936 & 100 & 0.004 & 0.500 \\
Case III-refined & 0.945 & 0 & 0 & 0 \\
\bottomrule
\end{tabular*}
\end{table*}

Fig.~\ref{fig:lv-voltage} and Table~\ref{tab:lv-voltage-security} show the LV voltage security performance. Each voltage violation is counted separately for each bus, phase, and time interval. Case I leads to the most severe voltage problems, with a daily minimum voltage of 0.872~p.u., 738 voltage violations, a maximum violation depth of 0.068~p.u., and a violation duration of 1.50~h. Case II partially improves voltage performance, increasing the daily minimum voltage to 0.888~p.u. and reducing the number of voltage violations to 608. However, voltage violations still remain. 

Case III-initial substantially improves the voltage profile, but still results in a daily minimum voltage of 0.936~p.u. and 100 voltage violations over two 15-min intervals. After the refinement step, the daily minimum voltage increases to 0.945~p.u., while the number of voltage violations, maximum violation depth, and violation duration are all reduced to zero. The refined trajectory therefore passes the detailed three-phase verification and is accepted. These results demonstrate that the sensitivity-based schedule-refinement step is sufficient to remove the residual voltage violations in the studied case. 

These results show a clear trade-off between flexibility utilisation and LV network security. Unrestricted optimisation and fixed prosumer limits can deliver more flexibility than requested, but this comes with higher rebound and unacceptable voltage violations. The fixed limit improves voltage performance relative to the unrestricted case, but it is still insufficient to guarantee secure LV operation. By contrast, the DOE-constrained strategy, complemented by the refinement step, provides the most balanced outcome: it closely tracks the requested service, reduces rebound, and maintains customer thermal comfort. Although the initial DOE-constrained schedule exhibits residual undervoltage violations, the maximum violation depth is only 0.004~p.u., equivalent to 0.4\% of the nominal voltage. The refinement step removes these violations and restores all LV voltages to within the statutory limits in the studied case. This confirms that DOEs can act as an effective operational interface between DNO-side network security requirements and aggregator-side flexibility scheduling.

\section{Conclusion}\label{sec:conclusion}

This paper developed a DOE-based hierarchical coordination framework for flexibility service provision in integrated MV--LV distribution networks. The proposed framework comprises three core stages. First, the DNO constructs customer-level dynamic operating envelopes. Second, the DNO determines a PCC-level flexibility request through MV-level optimisation. Third, the LV aggregator schedules residential flexible resources, including heat pumps and shiftable loads, within the provided DOEs to deliver the requested flexibility service. After these three stages, the resulting joint trajectory is evaluated using a detailed three-phase network model and, where required, subjected to the sensitivity-based schedule-refinement step.

 An error analysis framework was also introduced to evaluate convex-hull DOE approximation against the reference feasible region using directional NMAE and NMaxAE metrics. The results show that outward deviations are mainly related to convexification, whereas inward deviations are associated with insufficient boundary sampling or conservative feasibility-threshold tuning. Increasing the number of samples reduces missed feasible regions, while tightening the feasibility threshold improves conservativeness at the expense of usable flexibility.

At the MV level, simulation results show that the coordinated MV--LV framework can improve MV network operation by reducing substation power-limit violations and restoring the MV voltage within statutory limits. The MV-level optimisation also generates a feasible flexibility request for the LV aggregator. At the LV level, unrestricted and fixed-limit scheduling can violate voltage limits and lead to larger post-service rebound. In contrast, DOE-constrained scheduling, complemented by the refinement procedure, maintains all LV voltages within statutory limits, reduces rebound energy, and preserves indoor thermal comfort while closely tracking the requested flexibility service. Overall, the results confirm that DOEs can serve as an effective operational interface between DNO-side network requirements and aggregator-side flexibility scheduling.

Future work will extend the proposed framework in several directions. First, uncertainty-aware decision-making will be investigated to account for forecast errors in demand, renewable generation, and ambient temperature. Second, conservative inner approximations and boundary-oriented sampling techniques will be explored to improve DOE accuracy in non-convex feasible regions and to reduce convexification-related outward errors. Third, more efficient sampling strategies or surrogate-based approaches will be developed to reduce the computational burden associated with Latin hypercube sampling and repeated power-flow evaluations. Fourth, the scalability to larger MV--LV systems and its integration with real-time or model predictive control-based operational frameworks will be investigated. Finally, the framework will be extended to consider service stackability, allowing residential flexible resources to provide multiple services either simultaneously or sequentially, thereby improving their economic value.

\appendix
\numberwithin{equation}{section}
\section{Linearised DistFlow model and EES operation constraints}
\label{app:distflow_ees}
This appendix provides the linearised DistFlow equations used for MV network modelling and the EES operation constraints used in the MV-level optimisation.
\subsection{Linearised DistFlow model}
\label{app:distflow_model}
For line $(i,j)$ and time $t$, the linearised DistFlow formulation is given by
\begin{subequations}
\label{app:eq:distflow}
\begin{align}
& P_{ij,t} = \sum_{k\in\mathcal{N}_{j}} P_{jk,t} - p_{j,t}, && \forall (i,j),\; t\in\mathcal T, \label{app:eq:distflow_P}\\
& Q_{ij,t} = \sum_{k\in\mathcal{N}_{j}} Q_{jk,t} - q_{j,t}, && \forall (i,j),\; t\in\mathcal T, \label{app:eq:distflow_Q}\\
& U_{i,t} - U_{j,t} = 2\left(r_{ij}P_{ij,t}+x_{ij}Q_{ij,t}\right), && \forall (i,j),\; t\in\mathcal T. \label{app:eq:distflow_U}
\end{align}
\end{subequations}
Here, $P_{ij,t}$ and $Q_{ij,t}$ are the active and reactive branch power flows, $U_{j,t}$ is the squared voltage magnitude at bus $j$, and $r_{ij}$ and $x_{ij}$ are the line resistance and reactance. The set $\mathcal N_j$ contains the downstream buses connected to bus $j$. 
\subsection{EES operation constraints}
\label{app:ees_constraints}
The EES charging and discharging powers are constrained by
\begin{subequations}
\label{app:eq:ees}
\begin{align}
&0
\le
P^{ch}_{s,t}
\le
\overline P^{ch}_{s} u^{ES}_{s,t},
\label{app:mv-ees-ch}\\
&0
\le
P^{dch}_{s,t}
\le
\overline P^{dch}_{s}
\left(1-u^{ES}_{s,t}\right),
\label{app:mv-ees-dch}\\
&u^{ES}_{s,t}
\in\{0,1\},
\label{app:mv-ees-binary}
\end{align}
\end{subequations}
for all $s\in\mathcal S$ and $t\in\mathcal T$. The binary variable $u^{ES}_{s,t}$ prevents simultaneous charging and discharging. 

The stored energy evolves as
\begin{equation}
E_{s,t+1}
=
(1-\lambda^{sd})E_{s,t}
+
\eta^{ch}_{s}P^{ch}_{s,t}\Delta t
-
\frac{P^{dch}_{s,t}}{\eta^{dch}_{s}}\Delta t,
\label{app:mv-ees-energy}
\end{equation}
for all $s\in\mathcal S$ and $t\in\mathcal T$. 

The energy limits and initial and terminal conditions are
\begin{subequations}
\label{app:eq:ees_energy_limits}
\begin{align}
&\underline E_s
\le
E_{s,t}
\le
\overline E_s,
&& \forall s\in\mathcal S,\; t\in\mathcal T,
\label{app:mv-ees-energy-limit}\\
&E_{s,1}
=
E^{0}_{s},
&& \forall s\in\mathcal S .
\label{app:mv-ees-initial}\\
&E_{s,T+1} = E_{s,1},
&& \forall s \in \mathcal{S}.
\label{app:mv-ees-end}
\end{align}
\end{subequations}
\printcredits

\end{document}